\documentclass{nashnova-paper}
\usepackage{xcolor}
\usepackage{amssymb}
\usepackage{amsmath}
\usepackage{amsthm}
\usepackage{bm}
\usepackage{multirow}
\usepackage{longtable}
\usepackage{needspace}
\usepackage{wrapfig}
\usepackage{float}
\usepackage{enumitem}
\usepackage{subcaption}
\usepackage{makecell}
\usepackage{adjustbox}
\usepackage{threeparttable}
\usepackage{booktabs}
\usepackage{array}
\usepackage{tabularx}
\usepackage{pifont}
\usepackage{xspace}
\usepackage{graphicx}
\usepackage{colortbl}
\usepackage{arydshln}
\usepackage{tikz}
\usetikzlibrary{positioning,arrows.meta,fit,calc,shapes.misc,backgrounds}

\newcommand{\paratitle}[1]{\noindent\textbf{#1}\quad}
\newcolumntype{Y}{>{\centering\arraybackslash}X}
\newcolumntype{C}[1]{>{\centering\arraybackslash}m{#1}}
\theoremstyle{definition}

\AtBeginEnvironment{tabular*}{\sffamily}

\newcommand{\glm}{\mbox{GLM-5.3-Flash}}
\newcommand{\shname}{\mbox{Self-Harness}}
\newcommand{\hb}{\mbox{Hedge-Bench}}
\usepackage{rotating}

\setcitestyle{numbers,square,comma}
\makeatletter\renewcommand\NAT@sort{2}\renewcommand\NAT@cmprs{1}\makeatother
\newcommand{\methodname}{\mbox{NovaHarness}}
\newcommand{\codeurl}{https://github.com/NashnovaResearch/NovaHarness}
\newcommand{\nsub}[2]{#1_{\scriptscriptstyle\mathrm{#2}}}
\DeclareMathOperator{\spread}{spread}

\usepackage{algorithm}
\usepackage{algpseudocode}

\newcommand{\algpart}[2]{\Statex\hspace{\algorithmicindent}\textcolor{nnPurple}{$\blacksquare$}~\textbf{Part #1}\quad\textbf{#2}}
\newcommand{\algfn}[1]{\textbf{#1}}
\definecolor{tabhead}{HTML}{F1EEF8}
\definecolor{tabours}{HTML}{E7E0F5}
\usepackage{caption}
\usepackage{siunitx}
\title{NovaHarness: Recursive Self-Improvement of Financial Agent Harnesses}
\author{NashNova Research}
\renewcommand{\nnRunningTitle}{NovaHarness}
\hypersetup{pdftitle={NovaHarness: Recursive Self-Improvement of Financial Agent Harnesses},pdfauthor={NashNova Research}}

\abstract{\looseness=-1 Financial agents are increasingly critical for real-world financial analysis. Their performance depends heavily on the harness orchestrating retrieval and reasoning, but effective harnesses are hard to design by hand. This has motivated recursive self-improvement (RSI) to evolve agent harnesses automatically. Existing harness RSI mostly targets coding, where binary, verifiable outcomes provide a clear feedback signal. However, financial tasks lack such a signal and exhibit high execution variance: across repeated runs of the same task, scores average a 10-point standard deviation, and runs with identical scores differ in token usage by up to 9.24$\times$. This variance complicates attribution and substantially raises the cost of evaluation. To address these challenges, we introduce \textbf{\methodname{}}, evolved financial agent harnesses and the RSI framework that produces them. To diagnose failures, the framework turns this variance into signal by contrasting high- and low-scoring runs of the same task along a financial evidence chain to pinpoint where the harness breaks down. To lower evaluation cost, it tests candidate changes jointly in a randomized on/off pool, randomly toggling each on or off with per-task balance---ideally reducing evaluation runs for $K$ candidates from $O(K)$ to $O(1)$ and deciding eight changes in 62.2\% less time than one-by-one testing. Evolved independently on \mbox{FrontierFinance}, \mbox{FinFIRST}, and \hb{}, \methodname{} outperforms \shname{} by 13.4\% on average and surpasses the hand-engineered Finance Agent v2 on all three benchmarks. Beyond benchmark gains, these runs distill actionable takeaways for financial agent harness design. Code is available at \href{\codeurl}{this link}.}
\begin{document}
\maketitle
\suppressfloats[t]

\vspace{-12pt}
\begin{figure}[H]
  \centering
  \includegraphics[width=0.90\linewidth,trim=32 10 62 10,clip,
  keepaspectratio]{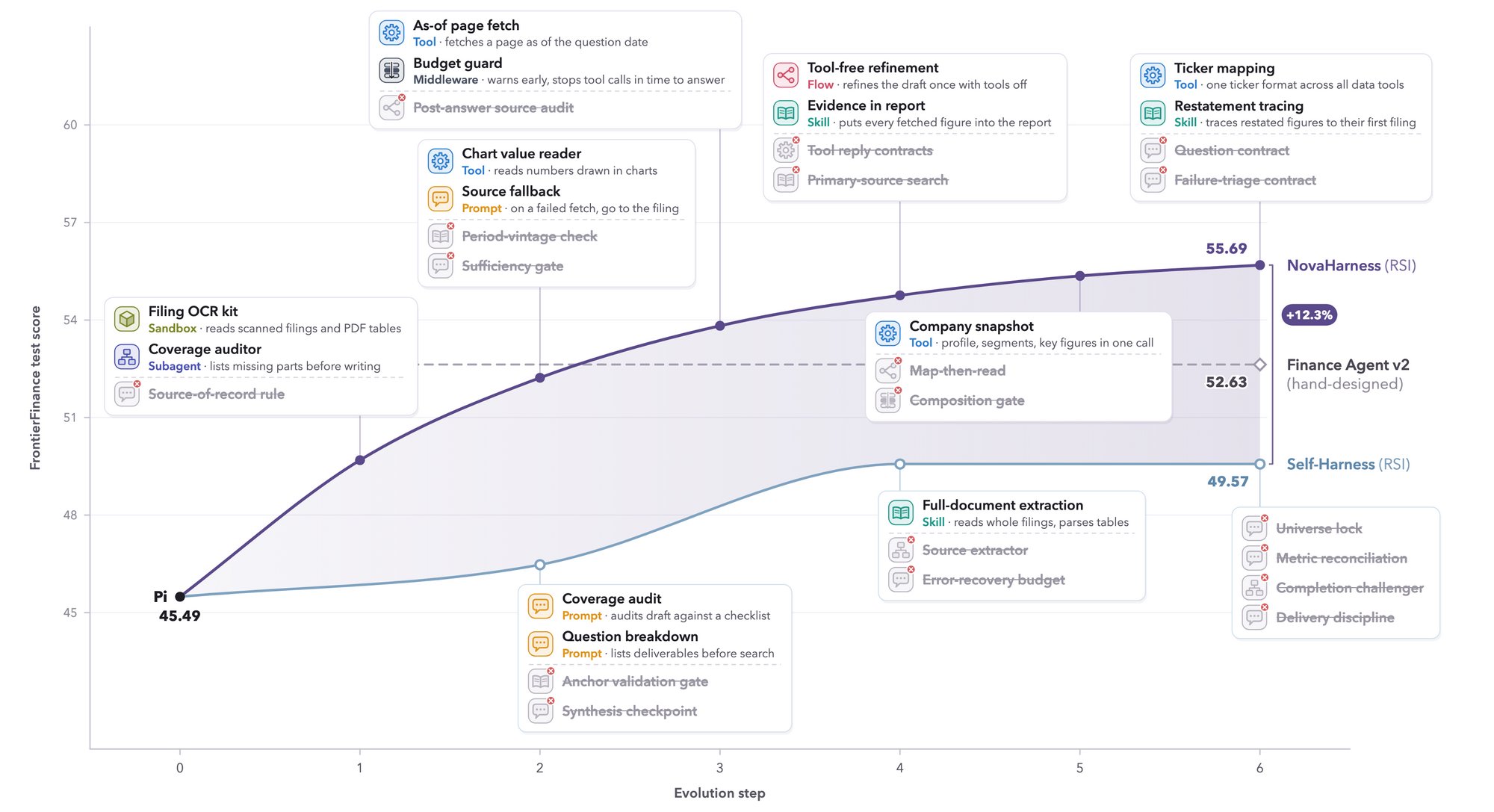}
  \captionsetup{justification=centering}
  \caption{Test score on FrontierFinance across RSI iterations.}
  \label{fig:rsi-trajectory}
\end{figure}
\setmainfont{Merriweather}[WordSpace={1,1.2,0.6},Path=assets/nashnova-paper/fonts/,Extension=.ttf,UprightFont=*-Regular,BoldFont=*-Bold,ItalicFont=*-Italic,BoldItalicFont=*-BoldItalic]\normalfont
\setlength{\textfloatsep}{16pt plus 4pt minus 2pt}
\setlength{\intextsep}{12pt plus 2pt minus 2pt}
\thickmuskip=5mu plus 1mu minus 1mu
\medmuskip=4mu plus 1mu minus 2mu
\hyphenation{FrontierFinance NovaHarness ModularRSI FinFIRST HarnessPro HarnessLens Self-Harness}
\renewcommand{\paratitle}[1]{\noindent\textbf{#1}\hspace{0.5em}}
\setlength{\lineskiplimit}{-2.5pt}
\setlength{\lineskip}{0pt}
\setlength{\emergencystretch}{3em}\tolerance=1500 \hyphenpenalty=50
\widowpenalty=10000
\clubpenalty=10000
\displaywidowpenalty=10000
\captionsetup{singlelinecheck=false}
\captionsetup[table]{singlelinecheck=true}

\section{Introduction}
\label{sec:introduction}

Financial agents are increasingly critical for real-world financial analysis~\cite{finrobot,finfirst,hedgebench,frontierfinance}. Answering a single financial query often requires many turns of retrieval and reasoning, where an error at any step can derail the final answer. Consequently, an agent's performance depends heavily on its \emph{harness}---the surrounding system comprising its tools, prompts, control flow, and supporting modules~\cite{agenticfinbench}. Manually designing effective harnesses for complex financial workflows is difficult and brittle, as hand-engineered rules rarely anticipate every failure mode. This motivates recursive self-improvement (RSI) to evolve harnesses automatically: the agent system repeatedly diagnoses its own failures, modifies its harness, and retains changes that help~\cite{metaharness,selfharness,rho,modularrsi}.

\begin{figure}[H]
\centering
\includegraphics[width=0.80\linewidth]{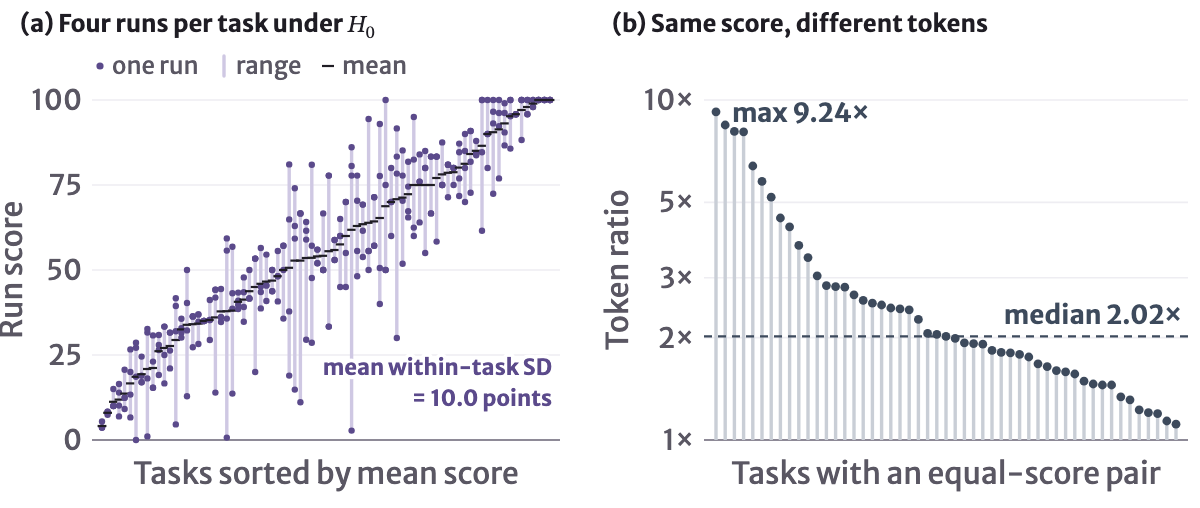}
\caption{Variability of $H_0$ over four \glm{} runs per task on 80 FrontierFinance training tasks. (a) Run scores (dots), their range (bar), and mean (dash) per task. (b) Largest token ratio between equal-score runs.}
\label{fig:variability}
\end{figure}

Applying RSI to finance, however, is uniquely challenging. Existing harness RSI methods, such as Meta-Harness~\cite{metaharness} and \shname{}~\cite{selfharness}, mainly target coding, where outcomes are binary and verifiable. By contrast, financial answers earn partial credit against rubric items rather than meeting binary pass/fail criteria, and tasks exhibit high run-to-run variance in both quality and cost. On a given FrontierFinance task under a fixed model and harness, repeated runs average a 10.0-point standard deviation on a 100-point scale (Figure~\ref{fig:variability}a), while equal-score runs can differ by up to 9.24$\times$ in token usage (Figure~\ref{fig:variability}b). This ambiguity and variance make it difficult to distinguish genuine harness defects from random noise, or to pinpoint which component caused a failure. High variance also makes evaluation costly, because reliable estimates require many runs per candidate; testing changes one by one multiplies this overhead while measuring each edit in isolation from the others it will later be merged with.

To address these challenges, we introduce \methodname{}, evolved financial agent harnesses and the RSI framework that produces them from a starting harness $H_0$ (Figure~\ref{fig:overview}). To diagnose failures, the framework turns variance into signal: because the best run of a task shows behavior the current harness can already elicit, it serves as a reference for lower-scoring runs (\emph{same-task contrasts}). Since financial failures rarely surface as explicit tool errors, the framework maps their first divergence onto a financial evidence chain (\emph{evidence-chain localization}), allowing a proposer agent to turn recurring cross-task defects into candidate changes. To lower evaluation cost, instead of testing candidate changes sequentially in isolation, the framework runs all candidates jointly in a single \emph{randomized on/off pool}, randomly toggling each on or off with per-task balance. This estimates every candidate's effect simultaneously alongside the other candidate changes it may be combined with, while passing candidates are admitted only after a second validation check (\emph{two-level admission}). Ideally, this randomized on/off pool reduces evaluation runs for $K$ candidates from $O(K)$ to $O(1)$, deciding eight changes in 62.2\% less time than one-by-one testing.

Evolved independently for three epochs on FrontierFinance~\cite{frontierfinance}, FinFIRST~\cite{finfirst}, and \hb{}~\cite{hedgebench}, \methodname{} raises the FrontierFinance test score of $H_0$ from 45.49 to 55.69 (Figure~\ref{fig:rsi-trajectory}), outperforms \shname{} by 13.4\% on average across the three benchmarks, and surpasses the hand-engineered Finance Agent v2~\cite{valsfa} in every evaluated setting.

Our main contributions are:
\begin{itemize}[leftmargin=*,itemsep=2pt,topsep=2pt]
  \item We propose a finance-oriented RSI framework that diagnoses failures via same-task contrasts along a financial evidence chain and lowers evaluation cost via a randomized on/off pool with two-level admission.
  \item Evolved independently across FrontierFinance, FinFIRST, and \hb{}, harnesses produced by \methodname{} consistently outperform both \shname{} and the hand-engineered Finance Agent v2.
  \item We distill actionable design takeaways for financial agent harnesses across data interfaces, analytical reasoning, and audited synthesis.
\end{itemize}

\section{Related Work}
\label{sec:related-work}
\paratitle{Financial agents and benchmarks.}
Early financial models and benchmarks such as BloombergGPT~\cite{bloomberggpt}, FinQA~\cite{finqa}, ConvFinQA~\cite{convfinqa}, DocFinQA~\cite{docfinqa}, and FinanceBench~\cite{financebench} focus on domain pretraining, numerical reasoning, and evidence-backed question answering over financial reports. More recent suites---FrontierFinance~\cite{frontierfinance}, FinFIRST~\cite{finfirst}, \hb{}~\cite{hedgebench}, and AgenticFinBench~\cite{agenticfinbench}---expand evaluation to open-ended analysis, source-traceable retrieval, and realistic multi-step reasoning. To handle these multi-turn tasks, systems such as FinRobot~\cite{finrobot}, FinCon~\cite{fincon}, TradingAgents~\cite{tradingagents}, and Finance Agent v2~\cite{valsfa} coordinate specialized roles, tools, and workflows within hand-engineered harnesses. However, hand-engineered harnesses remain brittle across diverse financial tasks. Rather than manually designing another fixed system, we study how to evolve financial agent harnesses automatically from execution evidence.

\paratitle{Automatic harness optimization.}
Early methods optimize narrow harness layers using execution feedback or labeled validation sets: Reflexion~\cite{reflexion}, DSPy~\cite{dspy}, TextGrad~\cite{textgrad}, and GEPA~\cite{gepa} optimize prompts, verbal reflections, or declarative pipelines, while GPTSwarm~\cite{gptswarm}, ADAS~\cite{adas}, and AFlow~\cite{aflow} search over agent graphs and code-represented workflows. Subsequent work expands optimization to full self-modifying harnesses: the Darwin G\"odel Machine~\cite{dgm} evolves open-ended coding agents, Meta-Harness~\cite{metaharness} searches over harness implementations using prior code, scores, and traces, \shname{}~\cite{selfharness} mines verifier-grounded weaknesses to validate targeted edits, and ModularRSI~\cite{modularrsi} studies modular recursive harness self-improvement. Closest to our setting, recent methods analyze multiple runs per task or incorporate execution cost: GUI-HARVEST~\cite{guiharvest} jointly analyzes repeated executions of the same task to derive validated runtime changes, RHO~\cite{rho} leverages cross-trajectory consistency and pairwise self-preference to optimize skills and tools without external grading, and HarnessPro~\cite{harnesspro} extends label-free multi-run RSI to performance--cost trade-offs. However, these approaches generally evaluate candidates one by one and lack domain-structured failure localization. By comparison, our framework localizes score failures using same-task reference runs on a financial evidence chain, compares cost across equal-score runs, and evaluates all candidates jointly in one randomized on/off pool. Table~\ref{tab:compare} summarizes these differences.

\begin{table}[!htb]\centering\small
\setlength{\tabcolsep}{4.5pt}
\caption{Comparison with prior harness self-improvement methods. \emph{Feedback} is how runs are graded during evolution, and \emph{Attribution} is how failures are attributed and localized.}\label{tab:compare}
\begin{tabular}{@{}lccccc@{}}
\toprule
\rowcolor{tabhead}Method & Goal & Scope & Feedback & Attribution & Evaluation \\
\midrule
AFlow~\cite{aflow} & Score & Workflow & Ground truth & Single-run & Per candidate \\
GEPA~\cite{gepa} & Score & Prompts & Ground truth & Single-run & Per candidate \\
RHO~\cite{rho} & Score & Skills + tools & Label-free & Multi-run & Per candidate \\
\shname{}~\cite{selfharness} & Score & Harness & Ground truth & Single-run & Per candidate \\
HarnessPro~\cite{harnesspro} & Score + Cost & Harness & Label-free & Multi-run & Per candidate \\
\midrule
\rowcolor{tabours}\textbf{\methodname{} (ours)} & \textbf{Score + Cost} & \textbf{Harness} & \textbf{Rubric} & \textbf{Contrast + evidence chain} & \textbf{On/off pool} \\
\bottomrule
\end{tabular}
\end{table}

\section{Method}
\label{sec:method}

\subsection{Overview and Problem Setting}
\label{sec:method-overview}

\begin{figure}[H]
\centering
\includegraphics[width=\linewidth]{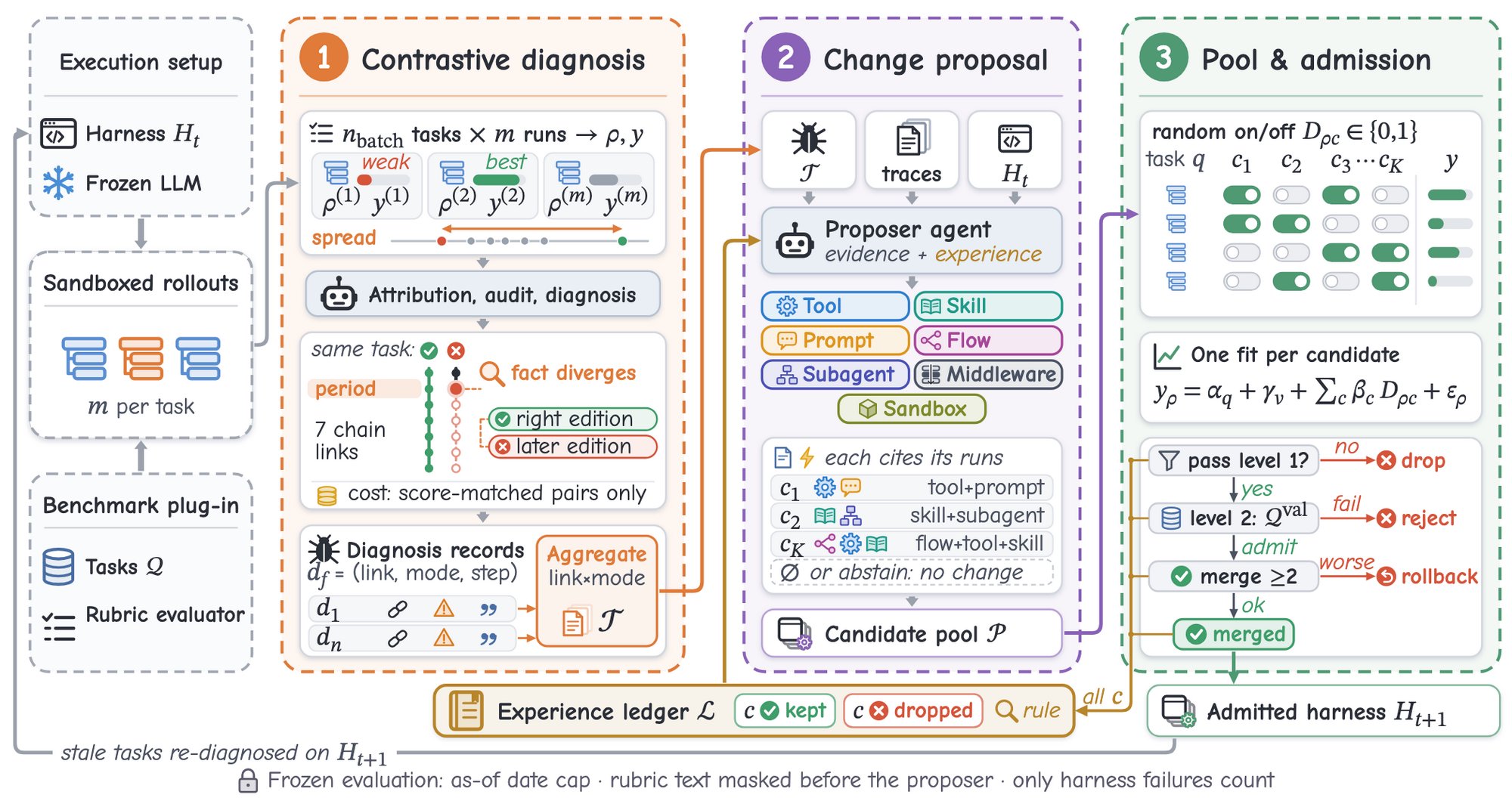}
\caption{One evolution step of \methodname{}. (1) Contrastive diagnosis compares low- and high-scoring runs under $H_t$ to form targets. (2) Change proposal turns each target into a candidate change. (3) The randomized on/off pool estimates each change's effect, and two-level admission merges the passing changes into $H_{t+1}$.}
\label{fig:overview}
\end{figure}

\methodname{} evolves a starting harness $H_0$ into a specialized harness $H_T$ in three stages (Figure~\ref{fig:overview}, Algorithm~\ref{alg:main}): contrastive diagnosis forms targets from recurring failures of $H_t$, change proposal turns targets into candidate changes, and a randomized on/off pool evaluates all candidates jointly before two-level admission merges winners into $H_{t+1}$. Part~1 (diagnosis and proposal) runs concurrently with Part~2 (pool and admission).

\paratitle{Problem setting.}
Each task $q$ is a financial question with rubric items; a run $\rho$ of a fixed model under harness $H$ yields rubric score $y_\rho$ (zero if crashed) and token-priced model cost $C_\rho$ (USD). A harness is a modular directory spanning seven component layers---\textbf{Tool}, \textbf{Sandbox}, \textbf{Skill}, \textbf{Prompt}, \textbf{Middleware}, \textbf{Subagent}, and \textbf{Flow} (Appendix~\ref{app:boundary})---starting from Pi~\cite{pi} ($H_0$) behind a frozen evaluation boundary. A change $c$ is a set of file edits applied as $H\oplus c$. Evolution uses disjoint training, validation, and unseen test splits, firing a proposal step after each mini-batch of newly diagnosed tasks over a fixed number of epochs (fixed hyperparameters in Appendix~\ref{app:config}).

\begin{algorithm}[t]
\footnotesize
\caption{The \methodname{} evolution loop. Part~1 and Part~2 share state and run concurrently; $t$ advances at merges and rollbacks.}
\label{alg:main}
\begin{algorithmic}[1]
\Require $H_0$, training and validation splits
\Ensure evolved harness $H_T$; experience ledger
\State $t\gets0$;\enspace $\mathrm{pool},\mathrm{evidence},\mathrm{admitted}\gets\emptyset$;\enspace $\mathrm{queue}\gets\text{training split}$
\While{epochs remain}
\algpart{1}{Contrastive diagnosis and change proposal (stages 1--2)}
\For{each task $q$ in the next mini-batch from $\mathrm{queue}$}
\State $\mathrm{runs}_q\gets\algfn{Run}(H_t,q)$ \Comment{extra runs if $\spread_q$ is narrow and $b_q$ is not uniformly high}
\State extract same-task and cost contrasts from $\mathrm{runs}_q$; localize each failure on evidence chain \Comment{Sec.~\ref{sec:method-diagnosis}}
\State add contrast records to $\mathrm{evidence}$
\EndFor
\State $\mathrm{targets}\gets\algfn{Aggregate}(\mathrm{evidence})$;\enspace update experience ledger and distilled experience
\For{each target in $\mathrm{targets}$ \textbf{in parallel}}
\State $c\gets\algfn{Propose}(\text{target, runs, brief},H_t,\text{ledger, distilled experience})$;\enspace \textbf{if} $\algfn{Gate}(H_t\oplus c)$ \textbf{then} enqueue $c$ into $\mathrm{pool}$
\EndFor
\algpart{2}{Randomized on/off pool and two-level admission (stage 3)}
\Repeat
\State draw training task $q$; run a randomized block of $H_t\oplus\{c\in\mathrm{pool}:D_{\rho c}=1\}$; refit $(\hat\beta_c,z_c)$ on $W_c$ \Comment{Eq.~\eqref{eq:ols}}
\State drop harmful/futile $c$ or pass level~1 (with as-of check); re-validate top pass on validation split \Comment{Eq.~\eqref{eq:level2}}
\If{$\mathrm{admitted}\neq\emptyset$ and no re-validation is running}
\State $H_{t+1}\gets\algfn{Merge}(H_t,\mathrm{admitted})$ (roll back if worse); $t\gets t+1$; $\mathrm{admitted}\gets\emptyset$; re-queue stale tasks
\EndIf
\Until{mini-batch diagnosed or $\mathrm{queue}=\emptyset$}
\State \textbf{if} $\mathrm{queue}=\emptyset$ \textbf{then} refill $\mathrm{queue}$ with training split \Comment{next epoch on current $H_t$}
\EndWhile
\State \Return $H_T$, experience ledger
\end{algorithmic}
\end{algorithm}

\subsection{Contrastive Diagnosis}
\label{sec:method-diagnosis}

Because repeated runs of one task share the model and harness, contrasting them isolates agent choices. Code selects which runs to compare.

\paratitle{Same-task and cost contrasts.}
Each training task $q$ receives repeated runs under $H_t$, with best score $b_q=\max_{\rho}y_\rho$ and spread $\spread_q=b_q-\min_{\rho}y_\rho$ (receiving extra runs if $\spread_q$ is narrow and $b_q$ is not uniformly high). When $b_q$ is sufficiently high and $\spread_q$ is wide, the lowest-scoring runs sufficiently below $b_q$ are paired with the best run (\emph{run contrast}); otherwise, unless $b_q$ is uniformly high (which yields no failure record), the lowest-scoring runs are analyzed alone without a strong reference (\emph{single-run route}); per-item contrasts additionally pair runs that pass vs.\ miss an individual rubric item. Separately, \emph{cost contrasts} pair equal-score runs with starkly different token/tool effort when unneeded steps explain a sufficient share of the USD gap (Appendix~\ref{app:contrasts}).

\paratitle{Evidence-chain localization and targets.}
Financial failures rarely surface as tool errors (only 2 of 40 audited records; retrieval errors occur at 24\% in both passed and failed FinFIRST runs). After attribution and fixability auditing, diagnosis maps each fixable failure onto a seven-link \emph{financial evidence chain}---entity, period and version, definition, source and retrieval, derivation, citation, and judgment coverage---recording the needed fact, earliest failing link, failure mode, divergence step, and an executable predicate verified to separate the failing run from the reference run (Appendix~\ref{app:diagnosis}, Table~\ref{tab:taxonomy}). Recurring fixable records across enough distinct tasks aggregate into a (link, failure mode) \emph{score target} with a rubric-masked \emph{finance brief}, while cost records aggregate by harness component into \emph{cost targets}.

\subsection{Change Proposal}
\label{sec:method-proposal}
\label{sec:method-ledger}
Each target goes to a proposer agent that may edit any file in a private copy of $H_t$ (or abstain), given its supporting runs, finance brief, the experience ledger, and distilled experience, with rubric-only text masked (Appendix~\ref{app:proposal}). Candidates must pass trial runs on target tasks plus syntax, duplicate, and conflict gates. To avoid repeating failed ideas, the ledger records every evaluated change's edits, target, decision, pool effects, re-validation pass/fail status, and a behavioral cause inferred from on/off pool contrasts, periodically summarized into distilled experience.

\subsection{Randomized On/Off Pool}
\label{sec:method-pool}
Testing $K$ candidates one by one requires $K$ separate run sets, whereas our randomized on/off pool evaluates multiple merge-compatible candidates together so evaluation cost stays $O(1)$ in $K$ without interactions (Figure~\ref{fig:throughput}, Appendix~\ref{app:pool-cost}). Each drawn training task runs in a randomized block of runs: mutually exclusive candidates form an exclusive group, while every other candidate $c$ is switched on in half of each block independently~\cite{boxhunter,kohavi}. On the window $W_c$ of runs since $c$ entered, we estimate all effects jointly via OLS:
\begin{equation}
y_\rho=\alpha_{q_\rho}+\gamma_{v_\rho}+\sum_{c'\in J_c}\beta_{c'}D_{\rho c'}+\varepsilon_\rho,\qquad z_c=\hat\beta_c/\mathrm{SE}_c,
\label{eq:ols}
\end{equation}
where $D_{\rho c}\in\{0,1\}$ switches $c$ on/off, $J_c$ is the set of candidates switched in $W_c$, $\alpha_q$ and $\gamma_v$ absorb task and harness-version effects, and $\mathrm{SE}_c$ is task-clustered (refitting on $\log C_\rho$ yields cost statistic $z^C_c$). Because other candidates are active in half of the runs, $\hat\beta_c$ consistently estimates $c$'s \emph{on-policy} main effect alongside co-evolving changes without an outcome model~\cite{zhaoding,hahn} (Appendix~\ref{app:estimation}).

\subsection{Two-Level Admission}
\label{sec:method-admission}
At periodic sequential \emph{looks}, score candidates are dropped early if harmful or futile, and pass level~1 once they accumulate enough pool runs if $z_c$ clears the level-1 threshold, non-inferiority holds, and an \emph{as-of check} (blocking significant rises in distinct post-as-of dates at unchanged answer length) does not fire (Appendix~\ref{app:pool}). Passing candidates are re-validated one at a time against $H_t$ on paired runs per validation task~\cite{rethinkharness}, and admitted when the combined pool-and-validation statistic clears a permutation-calibrated bar $\kappa$ bounding the null merge rate at 2\%:
\begin{equation}
Z_c=\frac{z_c+z^{\mathrm{val}}_c}{\sqrt2}\ge\kappa,
\label{eq:level2}
\end{equation}
subject to a non-degrading mean validation difference and a minimum paired sample size (Appendix~\ref{app:revalidation}). Cost candidates follow an analogous non-inferiority rule on log-cost (Appendices~\ref{app:pool}, \ref{app:revalidation}). Admitted changes merge into $H_t$ once no re-validation is active; multi-change commits that degrade validation confirmation pairs are rolled back.

\section{Experiments}
\label{sec:experiments}

\begin{table*}[t]
\centering
\footnotesize
\setlength{\tabcolsep}{3pt}
\caption{Test performance on three financial benchmarks. Each method answers every test task three times. Mean@3 and Best@3 are the mean and the highest score (0--100) of the three runs, averaged over tasks, and USD is the mean model cost per run.}
\label{tab:main}
\begin{tabularx}{\linewidth}{@{}l*{9}{>{\centering\arraybackslash}X}@{}}
\toprule
\multirow{2}{*}{\textbf{Method}} & \multicolumn{3}{c}{\textbf{FrontierFinance}} & \multicolumn{3}{c}{\textbf{FinFIRST}} & \multicolumn{3}{c}{\textbf{\hb{}}} \\
\cmidrule(lr){2-4}\cmidrule(lr){5-7}\cmidrule(l){8-10}
 & Mean@3$\uparrow$ & Best@3$\uparrow$ & USD$\downarrow$ & Mean@3$\uparrow$ & Best@3$\uparrow$ & USD$\downarrow$ & Mean@3$\uparrow$ & Best@3$\uparrow$ & USD$\downarrow$ \\
\midrule
\multicolumn{10}{c}{\textit{Model: \glm{}}} \\
\midrule
Vanilla (Pi) & 45.49 & 55.30 & 0.037 & 33.33 & 52.17 & 0.033 & 47.41 & 59.65 & 0.043 \\
Finance Agent v2 & 52.63 & 59.34 & 0.042 & 43.48 & 65.22 & 0.033 & 40.66 & 55.71 & 0.125 \\
\shname{} & 49.57 & 58.55 & 0.040 & 37.68 & 60.87 & 0.045 & 50.99 & 61.77 & 0.056 \\
\rowcolor{tabours}\textbf{\methodname{}} & 55.69 & 61.26 & 0.038 & 46.38 & 65.22 & 0.039 & 53.48 & 62.03 & 0.050 \\
\midrule
\multicolumn{10}{c}{\textit{Model: DeepSeek-V4.1-Flash}} \\
\midrule
Vanilla (Pi) & 46.68 & 54.00 & 0.105 & 49.28 & 78.26 & 0.070 & 49.57 & 57.82 & 0.218 \\
Finance Agent v2 & 54.62 & 61.09 & 0.271 & 52.17 & 69.57 & 0.148 & 50.18 & 60.91 & 0.253 \\
\shname{} & 50.92 & 61.23 & 0.121 & 53.62 & 86.96 & 0.120 & 53.67 & 63.83 & 0.261 \\
\rowcolor{tabours}\textbf{\methodname{}} & 56.46 & 61.89 & 0.113 & 55.07 & 86.96 & 0.110 & 56.77 & 63.93 & 0.245 \\
\bottomrule
\end{tabularx}
\end{table*}

\subsection{Setup}
\label{sec:exp-setup}

\paratitle{Benchmarks and metrics.}
We use FrontierFinance~\cite{frontierfinance}, 220 rubric-graded tasks with partial credit; FinFIRST~\cite{finfirst}, financial retrieval, sourcing, and traceability tasks scored by its official grader; and \hb{}~\cite{hedgebench}, hard financial reasoning tasks graded with rubrics and partial credit. The training/validation/test splits are 80/39/101 for FrontierFinance, 80/20/23 for FinFIRST, and 43/20/39 for \hb{}, whose split is by company so that no test company is seen during evolution.

\paratitle{Baselines and budget.}
We compare \emph{Vanilla}, the starting harness $H_0$ (Pi~\cite{pi}); \emph{Finance Agent v2}~\cite{valsfa}, the open-source financial agent harness of Vals AI, run without changes across all three benchmarks; and \shname{}~\cite{selfharness}, reimplemented on the same boundary, models, and splits. Because \shname{} mines binary verifier failures, we count a run as failed for \shname{} when its score is below 60 points. For each benchmark and backbone model, every evolving method runs an independent three-epoch evolution from $H_0$ on that benchmark's training and validation splits. Each method runs with two backbone models, \glm{} and DeepSeek-V4.1-Flash. Every method answers each test task three times. We report Mean@3 as the main metric and Best@3 as a secondary one, since at a matched mean a narrower gap between them indicates more consistent performance across runs.

\subsection{Main Results}
\label{sec:exp-main}

Table~\ref{tab:main} compares \methodname{} with the baselines across three financial benchmarks and two backbone models. With \glm{}, \shname{} improves Mean@3 over Vanilla across all three benchmarks, but raises execution cost by up to 36.4\% (FinFIRST: \$0.033 to \$0.045). In contrast, \methodname{} achieves the highest Mean@3 on every benchmark at lower cost than \shname{}, outperforming it by 13.4\% on average (+12.3\%, +23.1\%, and +4.9\%). On FrontierFinance, Mean@3 climbs steadily from 45.49 to 55.69 (Figure~\ref{fig:rsi-trajectory}), 6.12 points above \shname{} (\$0.038 vs.\ \$0.040); on FinFIRST, it leads by 8.70 points at 13.3\% lower cost (\$0.039 vs.\ \$0.045).

DeepSeek-V4.1-Flash shows the same trend: \methodname{} again outperforms Vanilla and \shname{} on all three benchmarks---reaching 56.46, 55.07, and 56.77 Mean@3 (+5.54, +1.45, and +3.10 over \shname{})---while spending less per run than \shname{} throughout. Across all six model--benchmark settings, \methodname{} also narrows the Best@3--Mean@3 gap relative to \shname{} (e.g., 10.31 to 5.43 on DeepSeek-V4.1-Flash and 8.98 to 5.57 on \glm{} for FrontierFinance), indicating more consistent execution across runs.

Compared with the hand-engineered Finance Agent v2, the results expose the brittleness of a fixed manual design across tasks and backbones. With \glm{}, Finance Agent v2 helps on FrontierFinance and FinFIRST but falls below Vanilla on \hb{} (40.66 vs.\ 47.41) at nearly triple the cost (\$0.125); with DeepSeek-V4.1-Flash, it barely improves on \hb{} (+0.61) while more than doubling cost on FrontierFinance (\$0.271) and FinFIRST (\$0.148). \methodname{} surpasses Finance Agent v2 in all six settings---leading by 12.82 points at 60.0\% lower cost on \glm{} \hb{} (\$0.050), and by 1.84--6.59 points on DeepSeek-V4.1-Flash while cutting FrontierFinance cost by 58.3\% (\$0.113). Rather than hand-engineering a separate harness for each task and model, \methodname{} automates this per-setting adaptation with higher accuracy and tighter cost control.

\subsection{Ablation}
\label{sec:exp-ablation}
\label{sec:exp-pool}

We ablate the three components of the framework on FrontierFinance, namely same-task contrasts, evidence-chain localization, and the randomized on/off pool. Each variant removes one component and keeps every other setting of the full framework, including the backbone model and the three epochs. Table~\ref{tab:ablation} reports Mean@3, Best@3, USD, and Time (h).

\begin{table}[!ht]
\centering
\small
\setlength{\tabcolsep}{4pt}
\caption{Ablation of the three core components on FrontierFinance test tasks (\glm{}). Time is the wall-clock hours needed to decide all candidate changes (`--' marks shared-pool variants evaluated under the same pool schedule).}
\label{tab:ablation}
\begin{tabular}{@{}l*{4}{c}@{}}
\toprule
\textbf{Variant} & Mean@3$\uparrow$ & Best@3$\uparrow$ & USD$\downarrow$ & Time (h)$\downarrow$ \\
\midrule
\rowcolor{tabours}\textbf{Full framework} & \textbf{55.69} & \textbf{61.26} & \textbf{0.038} & \textbf{67} \\
W/o same-task contrasts         & 52.78 & 59.21 & 0.040 & --  \\
W/o evidence-chain localization & 51.23 & 59.76 & 0.045 & --  \\
W/o randomized on/off pool      & 55.01 & 60.91 & 0.040 & 204 \\
\bottomrule
\end{tabular}
\end{table}

\paratitle{Same-task contrasts.} This variant diagnoses each failing run without a reference run. Mean@3 falls by 2.91 points (55.69 to 52.78) and USD rises by 0.002 (0.038 to 0.040): a lone failing run shows what went wrong but not where a better run diverged, so targets are vaguer and the pool rejects more candidates.

\paratitle{Evidence-chain localization.} This variant keeps the contrasts but describes each failure only by the agent's behavior, for example ``stopped early'', instead of naming the link of the evidence chain at which the needed fact was lost. Mean@3 falls by 4.46 points (55.69 to 51.23) and USD rises by 0.007 (0.038 to 0.045), because a behavioral description fits many unrelated fixes, whereas a target named by its link points the proposer to the tool or step where the needed fact is first lost.

\paratitle{Randomized on/off pool.} This variant tests each candidate on its own on/off runs, one after another, under the same admission rule. Wall-clock evaluation time increases more than threefold from 67 to 204 hours (the randomized on/off pool saves 67.2\% of evaluation time), while Mean@3 drops by 0.68 points (55.69 to 55.01) and USD rises slightly from 0.038 to 0.040. On eight fixed candidates evaluated twice on the 80 FrontierFinance training tasks (Figure~\ref{fig:throughput}), one-by-one evaluation used 2{,}600 graded runs and 11.95 hours to decide all eight, whereas the pool decided them from 1{,}868 runs in 4.52 hours, 62.2\% less time, admitting the same change 5.89 hours earlier (Appendix~\ref{app:pool-cost}).

\section{Evolved Designs for Financial Agent Harnesses}
\label{sec:exp-takeaways}

\begin{figure*}[t]
\centering
\includegraphics[width=\linewidth]{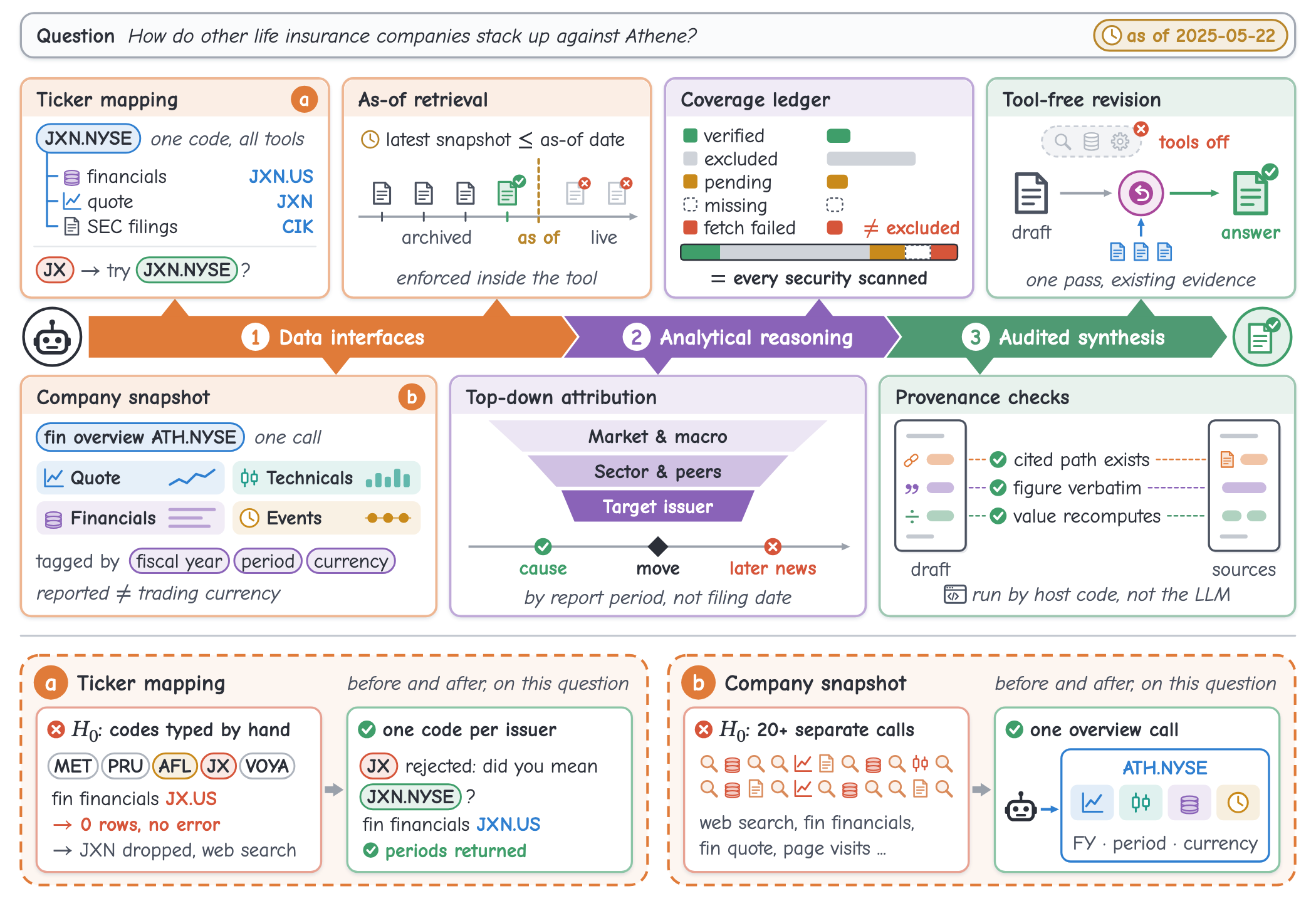}
\caption{Evolved financial harness designs across the three stages of financial research on a FrontierFinance test question. Top: seven evolved designs spanning data interfaces, analytical reasoning, and audited synthesis. Bottom: before-and-after comparisons against $H_0$ on the same question for (a)~\emph{Ticker mapping} and (b)~\emph{Company snapshot}.}
\label{fig:snapshot-secmaster}
\end{figure*}

Our RSI runs evolve modifications that distill practical takeaways for financial agent harness design. Below we organize the most distinctive designs around three stages of financial research---data interfaces, analytical reasoning, and audited synthesis (Figure~\ref{fig:snapshot-secmaster}).

\paratitle{Agent-friendly financial data interfaces.}
Raw financial APIs and web search expose agents to ambiguous tickers, fragmented lookups, and post-as-of revisions. Our evolved harnesses redesign the data interface around three principles:
\begin{enumerate}[leftmargin=*,itemsep=1pt,topsep=2pt]
  \item \textbf{Unified external entity identifiers:} Expose one canonical \texttt{ticker.exchange} code (e.g., MET.NYSE, 600519.SH) across all tools, translate it internally to each backend's expected format (country-suffixed symbol, bare ticker, or SEC CIK), and reject unknown codes with closest-match suggestions rather than silently returning empty rows (Figure~\ref{fig:snapshot-secmaster}a).
  \item \textbf{Consolidated company snapshots:} Provide a single overview command per issuer covering prices, technical indicators, financial statements, and recent events---tagging figures by fiscal year, reporting period, and reported currency apart from trading currency---so the agent starts from one consistent view instead of assembling context from scattered web searches (Figure~\ref{fig:snapshot-secmaster}b).
  \item \textbf{In-tool as-of cutoff enforcement:} Enforce point-in-time cutoffs directly inside retrieval tools by fetching archived page snapshots dated on or before the question date, rather than relying on prompts to ignore live revised pages (Figure~\ref{fig:casestudy2}).
\end{enumerate}

\paratitle{Structured analytical reasoning.}
Even with clean data interfaces, unconstrained agents fall into confirmation bias and incomplete screening. Two evolved analytical rules counter these failures:
\begin{enumerate}[leftmargin=*,itemsep=1pt,topsep=2pt]
  \item \textbf{Top-down attribution funnel and temporal causality:} Require price-move and fundamental-shift attribution to proceed top-down (\emph{Market \& Macro $\to$ Sector \& Peers $\to$ Target Issuer}) instead of bottom-up headline hunting, separating market-wide and sector moves from issuer-specific drivers. Pair this with temporal causality: post-move disclosures cannot explain prior returns, and financial-statement changes must align with reporting periods rather than filing release dates.
  \item \textbf{Explicit coverage accounting for wide screening:} For market-wide scans, require the agent to account explicitly for every security in the target universe---distinguishing verified matches, explicit exclusions, pending checks, missing data, and fetch failures---so retrieval errors are never silently treated as screened-out rejections and partial scans are never reported as full-market conclusions.
\end{enumerate}

\needspace{9\baselineskip}
\paratitle{Audited synthesis.}
Long writer trajectories rarely verify their own citations reliably and risk contaminating drafts with late external lookups. Two evolved safeguards address these failures:
\begin{enumerate}[leftmargin=*,itemsep=1pt,topsep=2pt]
  \item \textbf{Deterministic provenance checks:} Use host-side code rather than LLM self-inspection to verify before finalizing a draft that cited paths exist, quoted figures appear verbatim in their source files, and derived values recompute.
  \item \textbf{Tool-free final revision:} Restrict final revision to a single \emph{tool-free} pass over existing evidence so follow-up queries cannot pull in post-as-of facts and contaminate an otherwise valid answer.
\end{enumerate}

\FloatBarrier
\section{Conclusion}
\label{sec:conclusion}
We introduced \methodname{}, evolved financial agent harnesses together with the RSI framework that produces them. The framework contrasts low- and high-scoring runs of the same task on a financial evidence chain to localize where needed facts are lost, and evaluates all candidate changes together in a randomized on/off pool. Evaluated independently on FrontierFinance, FinFIRST, and \hb{}, \methodname{} consistently outperforms \shname{} and distills concrete design takeaways for financial agent harnesses. Only the evidence chain and the benchmark adapter are domain-specific: swapping in a new chain, such as statute, provision, and precedent, extends the framework to legal, medical, or deep-research agents.

\section{Contributions}
\label{sec:contributions}
\textbf{Contributors:} Ziyang He (\href{mailto:ziyang@nashnova.com}{ziyang@nashnova.com})\\[2pt]
\textbf{Project Leader:} Yong Hu (\href{mailto:yonghu@nashnova.com}{yonghu@nashnova.com})
\label{endofmain}

\FloatBarrier
\needspace{8\baselineskip}

\clearpage
\appendix

\section{Limitations and Future Work}
\label{app:limitations}

\paratitle{Frozen base weights and joint co-evolution.} \methodname{} keeps the base model fixed and evolves only the surrounding harness. While this substantially improves task performance and encodes financial workflow discipline, it cannot surpass fundamental base-model capability ceilings on tasks where no rollout succeeds (low-best tasks without a reference trajectory). Co-evolving the harness jointly with model weights---for example via supervised fine-tuning or reinforcement learning on trajectories produced by the evolved harnesses---is a natural next direction.

\paratitle{Broader SOTA models, starting harnesses, and transfer.} Our experiments evaluate two lightweight backbone models (\glm{} and DeepSeek-V4.1-Flash) on a single starting harness (Pi, $H_0$), running independent evolution per benchmark and backbone model. Extending evaluation to frontier flagship models across model families, distinct starting harness architectures, and zero-shot cross-benchmark or cross-model transfer of evolved harnesses remains important future work, since stronger models may favor different tool abstractions or lighter scaffolding.

\paratitle{Supervision, grading, and real-world deployment.} Evolution relies on rubric-graded offline benchmarks with \glm{} as grader under static as-of boundaries. Cross-checking test gains with multi-family judge panels and human financial analysts, reducing reliance on fine-grained rubrics in open-ended research tasks, and validating under live non-stationary market feeds---as well as in non-financial domains such as legal, medical, or general deep research by swapping in domain-specific evidence chains---are promising extensions.

\paratitle{Candidate interactions and long-horizon RSI.} The randomized on/off pool's $O(K)\to O(1)$ efficiency assumes predominantly additive main effects. Although conflict checks, solo level-2 re-validation, and post-merge confirmation rollbacks guard against harmful interactions, synergistic changes that only help when paired together can be missed. Developing interaction-aware pool estimators and studying open-ended, longer-horizon RSI without compounding harness maintenance overhead are left to future work.

\section{Scheduling and the Frozen Evaluation Boundary}
\label{app:loop}
\label{app:boundary}

\paratitle{Step-wise updates and scheduling.} An evolution step is one proposal round over all current evidence, not only the newest tasks; the mini-batch only decides when a step fires. A step fires when $\nsub{n}{batch}$ more training tasks have been diagnosed on the current harness, first diagnoses and re-diagnoses alike, when the diagnosis queue runs dry with fewer new diagnoses (a \emph{flush} step), or when nothing is left to diagnose or test (an \emph{idle} step). Diagnosis, proposer trials, and the pool run asynchronously in their own sandbox shares, so merges need not coincide with steps. If several proposal rounds are queued, only the latest runs, and it waits until every diagnosed task whose evidence comes from an older harness version, except uniformly high tasks, has been re-diagnosed, so every step proposes against the current harness. Re-validation and confirmation runs use the pool's sandbox share (Appendix~\ref{app:config}) and go before pool runs. The pool visits the training tasks in shuffled passes, four runs per visit. An admitted change is merged as soon as no re-validation or confirmation is running, so each level-2 test is made on the harness version it compares against. An evolution run stops after $E$ epochs over the training tasks.

\paratitle{Staleness.}
Before a step runs, every diagnosed task that is not uniformly high and whose evidence comes from an older harness version is re-diagnosed (Algorithm~\ref{alg:main}). Right after a commit, the following tasks are re-queued first: a training task that supports the merged change's problem, whose evidence carries that problem's harness tags, whose estimated score shift under the merged changes is at least 0.25 with $|z|\geq1.96$, or whose evidence is more than two harness versions old, together with any task whose score on at least 6 current pool runs has drifted from its diagnosis. When the diagnosis queue and the pool are both empty, the loop instead attributes the below-full-score pool runs of the current harness with every candidate off, at most 2 per task and 40 tasks, using the task's full-mark or else best other run as the reference.

\paratitle{Runs, cost, and the harness directory.}
A run that the harness crashes scores 0, whereas runs lost to provider, sandbox, or grader failures are retried and never scored. The cost of a run is its \emph{model cost}, the USD cost of its model replies, cache discounts included; it excludes web search, sandbox, and grading. We use \emph{run} for one execution and \emph{evolution run} for a whole session of the framework from $H_0$ to its final harness.
A harness is a directory of code and text that the evaluator runs as it is, and a change is any set of file edits that adds, edits, or deletes files. The seven component kinds, Tool, Skill, Prompt, Flow (the loop policy), Subagent, Middleware (code that rewrites model inputs or tool outputs between turns), and Sandbox, describe what a change touches rather than restrict it; for analysis each edited file is assigned to a kind by a fixed map from directories and files to kinds (prompt fields of \textsf{harness.json} to Prompt, the agent loop to Flow, tool definitions to Tool, and so on), and a new file outside the map is assigned by the kind its description names. A change is proposed, tested, merged, and rolled back as one unit, and two harness versions are combined by a per-file three-way merge (the root \textsf{harness.json} by its top-level keys).

\paratitle{Frozen evaluation boundary.}
Everything that keeps runs comparable lies in a fixed layer outside the harness directory that evolution cannot edit: the model proxy, the grader, the benchmark reference-answer filter, and the structured data bridge. Built-in market-data commands are held to each question's as-of date (date windows capped and post-cutoff rows removed), and web search applies date-window filtering where supported. However, live web pages and third-party statistical feeds can still expose later-revised series, and the frozen layer does not provide an archival snapshot tool---point-in-time archival retrieval is instead evolved inside the harness (Section~\ref{sec:exp-takeaways}, Figure~\ref{fig:casestudy2}). Distinct dates after the cutoff that final answers name feed the pool's as-of check (Appendix~\ref{app:pool}), which vetoes candidate changes that profit from post-as-of content. The model proxy fixes the model and enforces a wall-clock limit per run, a timeout per request, and an output-token limit per reply (1{,}200\,s, 240\,s, and 16{,}000 tokens); no request cap binds. Each model request carries a random nonce and cached responses are refused, since a gateway cache can replay an earlier answer.
The harness runs from a read-only snapshot in an isolated sandbox. A candidate whose added or changed lines name the benchmark or a task, or attempt to access benchmark reference material, is refused by the gate. The attribution and diagnosis agents see the rubric items a run missed and the grader's notes, but the text they pass on is masked: words and numbers found only in the rubric are removed, and the proposer never sees per-item grader reasons. Diagnosis reads each run's trajectory from the event log that the harness writes, while the fixed layer's own logs serve for cost and the as-of check.

\section{Contrast Selection and Diagnosis}
\label{app:contrasts}
\label{app:diagnosis}

This section gives the rules that select the runs compared in Section~\ref{sec:method} and how their failures are diagnosed. Rule constants in the appendices are on the $[0,1]$ score scale, so $0.02$ equals 2 points; effects and standard errors are reported in points.

\paratitle{Task patterns and routes.}
With $b_q$ and $\spread_q$ as in Section~\ref{sec:method-diagnosis}, we set $\delta=0.15$, $\nsub{b}{low}=0.5$, $\nsub{b}{high}=0.9$, $k=2$, and $\nsub{m}{ext}=4$. Table~\ref{tab:patterns} defines four patterns; a task with $\spread_q<\delta$ and $b_q<\nsub{b}{high}$ receives four more runs before diagnosis. On a high-spread task, up to two of the lowest-scoring runs with $y_\rho\leq b_q-\delta$ become failing runs $\rho^-$, each contrasted with the highest-scoring run, the reference run $\rho^+$. Low-best and flat tasks have no run that can serve as a reference, so up to two of their lowest-scoring runs are analyzed alone on the single-run route. Uniformly high tasks yield no failure record.

\begin{table}[!ht]
\centering
\small
\begin{tabular}{ll}
\toprule
Pattern & Condition \\
\midrule
Low-best & $b_q<\nsub{b}{low}$ \\
High-spread & $b_q\geq\nsub{b}{low}$ and $\spread_q\geq\delta$ \\
Uniformly high & $b_q\geq\nsub{b}{high}$ and $\spread_q<\delta$ \\
Flat & otherwise \\
\bottomrule
\end{tabular}
\caption{Score patterns of a task $q$, defined by its best score $b_q$ and spread $\spread_q$ (scores in $[0,1]$, $\delta=0.15$, $\nsub{b}{low}=0.5$, $\nsub{b}{high}=0.9$).}
\label{tab:patterns}
\end{table}

\paratitle{Item and cost contrasts.}
When per-item grades exist, an item contrast pairs, for a rubric item $j$, the lowest-scoring run that passes it with the highest-scoring run that misses it; runs that score zero, write no answer, or hit the budget limit never count as missing it. Items are ranked by the share of runs that miss them, up to three per task, and a single model call names, in generic terms, what the passing run did and the harness layer that could make the missing run do it; its output is masked. Cost is compared only between runs of comparable score, so that the cheaper run did not save cost by giving up. Two runs form a cost contrast when their scores differ by at most $0.02$ and the cost index (model requests, tokens, and wasted operations, relative to the task median) of the more expensive run is at least 1.5 times that of the cheaper one. A single model call aligns the two trajectories by sub-goal and names the steps of the expensive run that the cheaper run does not need, and code checks that these steps exist and account for at least 20\% of the dollar difference.

\paratitle{Attribution, audit, and decision analysis.}
Attribution has two passes: a single model call proposes a cause, and an attribution agent with trajectory tools tests it as a hypothesis, its cause replacing the hypothesis only if code verifies its cited observations. The audit agent then assigns one of six cause classes (harness defect, process gap, requirement stated only in the rubric, model capability, answer key, or data unavailable), and code checks its quotes, its sibling, and its cited observations. A record is fixable only when its class is harness defect, process gap, or a rubric-only requirement that a general procedure could meet, its claim is backed, and its confidence is not low. For each fixable record a decision analyst proposes a candidate divergence step with a counterfactual predicate over the next tool call that the reference run satisfies; clusters of these steps supply fallback targets only, separate from the divergence step and predicate of the diagnosis.

\begin{figure}[t]
\centering
\includegraphics[width=\linewidth]{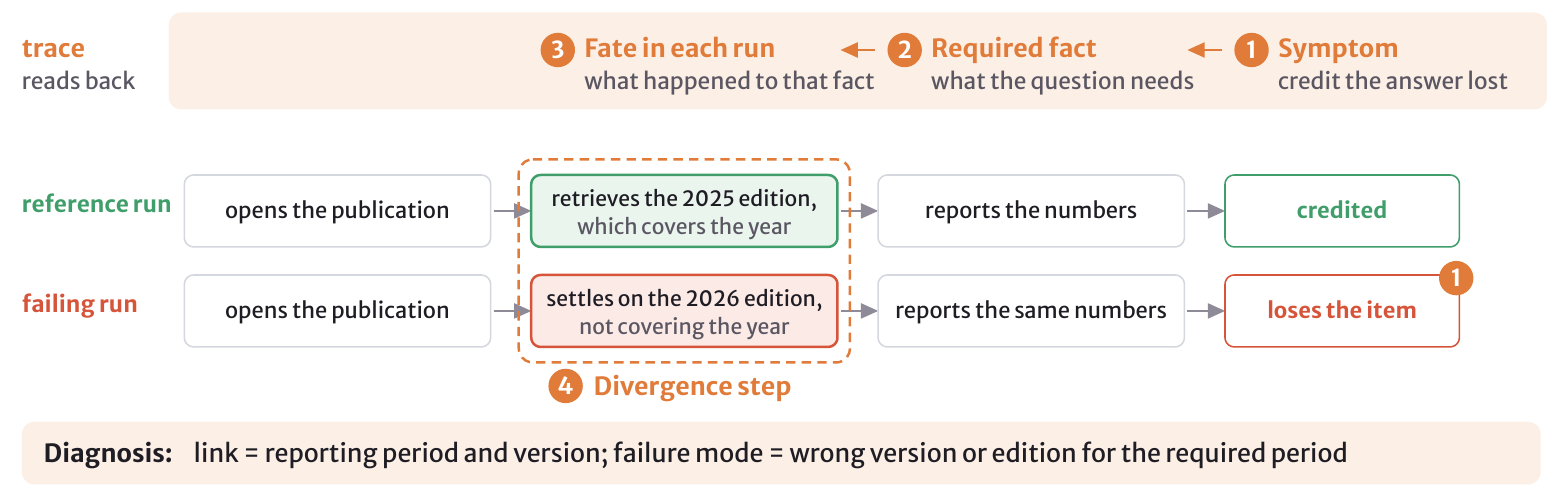}
\caption{A schematic fact-fate trace on a FinFIRST task. Both runs report the same numbers without tool failures, but they fork where the failing run settles on an edition that misses the requested year.}
\label{fig:fact-fate}
\end{figure}

\paratitle{Evidence-chain localization.}
Tool errors give few clues to where a run went wrong, because in an audit of 40 attributed failure records only 2 concern tools or the environment (Appendix~\ref{app:evidence}). Diagnosis therefore restates every failure record on the financial evidence chain (Table~\ref{tab:taxonomy}). In the example of Figure~\ref{fig:fact-fate}, two runs of one FinFIRST task report the same numbers, but only the reference run takes them from the edition of a publication that covers the requested year, so the record falls on the period and version link, and the divergence step is where the failing run settles on its edition. The diagnosis agent reads a dossier assembled by fixed code: the question, the missed rubric items with grader reasons, the attribution's behavioral description, each run's answer, and an evidence ledger of sources opened, periods and entities in call arguments, and the steps at which numbers are seen, written, and used. Earlier cause verdicts and proposed fixes are withheld, so the link decision cannot copy them. The agent checks the links in the order of Table~\ref{tab:taxonomy} and gives the link at the divergence step $s_f$, the earliest step at which the failing run commits to the choice that loses the content; its quote must occur in the failing run within one step of the step it names.

\begin{table*}[t]
\centering
\footnotesize
\setlength{\tabcolsep}{4pt}
\renewcommand{\arraystretch}{1.12}
\begin{tabularx}{\linewidth}{>{\raggedright\arraybackslash}p{2.5cm}>{\raggedright\arraybackslash}X>{\raggedright\arraybackslash}p{6.6cm}}
\toprule
Link or category & What it covers & Failure modes \\
\midrule
\multicolumn{3}{@{}l}{\textit{Categories}} \\
No agent choice & No step of the agent decided the loss & Same content as a credited answer; content unreachable by any run \\
Tool or environment & A harness tool or the sandbox misbehaved on a valid call & Tool malfunction; environment malfunction \\
Stopping & When work ends & Work continued after the agent stated sufficiency; run ended at a limit with the content undone \\
\midrule
\multicolumn{3}{@{}l}{\textit{Links of the financial evidence chain}} \\
Entity & The company, issuer, or security, and its identifier & Wrong entity; identifier resolving to another entity \\
Period and version & Fiscal period or date range, as-of date, version among time variants, coverage of requested periods & Wrong period; period not covered; data after the as-of date; wrong version or edition \\
Definition & What the number measures: line item, accounting basis, currency, unit, scale, precision & Measure definition; accounting basis; unit, currency, or scale; precision \\
Source and retrieval & Which sources were located, opened, and read, and how faithfully & Source choice; document not located or opened; failed fetch without alternative; reading fidelity; costly route \\
Derivation & Computing a value from inputs & Formula or inputs; arithmetic; required calculation missing \\
Citation & Whether each claim can be traced to its source & Citation missing; unresolvable form; misattributed \\
Judgment coverage & Which requested parts are addressed, framing, use of gathered material, basis of judgments & Part not covered; framing; content selection; analytic basis; content beyond the question \\
\bottomrule
\end{tabularx}
\caption{The financial evidence chain used by diagnosis, with seven links, three categories, and 32 failure modes. Rows follow the order in which the diagnosis agent checks them.}
\label{tab:taxonomy}
\end{table*}

\paratitle{Predicate.}
After the link and failure mode are fixed, the diagnosis writes the failure as a predicate in a small language of atoms over each run's ledger (addresses opened, periods and entities in call arguments, values seen, used, or written, tool failures, and how the run stopped). On a contrast the predicate must hold on the failing run and not on the reference run, and it may use only literals of the question and the runs. A predicate that fails gets one repair call that shows the truth table; if it still fails, the record is unverified and cannot support a target alone. On the single-run route there is no reference run, so the predicate is only checked on the failing run, and most cells combine such records with contrast records from other tasks.

\paratitle{Aggregation and the finance brief.}
A step aggregates every training task diagnosed so far whose evidence is not stale, and single-run records count toward a failure mode together with contrast records. Let $N$ be the number of tasks in the current evidence with a failing run attributed to a harness cause, and $\nsub{n}{sup}(N)=\max(3,\min(5,\lceil0.15N\rceil))$. A (link, failure mode) cell forms a target if its fixable records cover at least $\nsub{n}{sup}(N)$ distinct tasks and not all of its predicates are unverified; fixable records of a link outside any formed cell form a link-level target under the same rule. If no cell forms, the step falls back to clusters of decision-analyst divergence steps on at least 3 tasks, and then to problems grouped by the harness component the attribution names. Cost contrasts are grouped by the harness component their named steps concern. Targets with the same cause are merged and ranked by the number of fixable failing runs times the number of tasks before the cap of 12 per step; a problem the proposer declined is skipped for two steps, and each problem receives at most three tested attempts. The brief given to the proposer states the link and failure mode, support counts, divergence steps, verified predicates, failure descriptions, and what the reference run did, with words and numbers that appear only in the rubric masked.

\section{Evidence Behind Design Choices}
\label{app:evidence}

\paratitle{Run-to-run variance of the starting harness.} The statistics of Figure~\ref{fig:variability} come from four runs of $H_0$ on each of the 80 FrontierFinance training tasks with \glm{}, use the share of passed rubric items, and count only exactly identical scores as matched.
Between two runs of a task with exactly the same score, the largest ratio of uncached input plus output tokens has a median of 2.02$\times$ across the 51 tasks with such a pair and reaches 9.24$\times$. Taken over pairs instead of tasks, the median token ratio is 1.73$\times$ for the 108 identically scored pairs. Table~\ref{tab:sensitivity} repeats the statistic under looser score matching, with and without a score floor of 50 points, and for three cost measures, with thresholds fixed before the computation. The median of the per-task largest ratio stays between 1.91$\times$ and 2.52$\times$, whereas total tokens, which include cached context re-sent at every request, and model cost reach more than 100$\times$ on one pair.

\begin{table}[t]
\centering
\footnotesize
\setlength{\tabcolsep}{2.5pt}
\begin{tabular*}{\linewidth}{@{\extracolsep{\fill}}ccrrS[table-format=1.2]S[table-format=2.2]S[table-format=1.2]S[table-format=3.2]S[table-format=1.2]S[table-format=3.2]}
\toprule
& & & & \multicolumn{2}{c}{Uncached tokens} & \multicolumn{2}{c}{All tokens} & \multicolumn{2}{c}{Model USD} \\
\cmidrule(lr){5-6}\cmidrule(lr){7-8}\cmidrule(lr){9-10}
\makecell{Max score\\gap (points)} & \makecell{Both runs at\\least (points)} & {Tasks} & {Pairs} & {Median} & {Max} & {Median} & {Max} & {Median} & {Max} \\
\midrule
0 & --- & 51 & 108 & 2.02 & 9.24 & 2.12 & 134.46 & 2.15 & 115.86 \\
2 & --- & 58 & 131 & 2.06 & 9.24 & 2.21 & 134.46 & 2.18 & 115.86 \\
5 & --- & 73 & 200 & 2.12 & 19.65 & 2.12 & 134.46 & 2.33 & 115.86 \\
\midrule
0 & 50 & 34 & 76 & 1.91 & 8.06 & 2.11 & 134.46 & 2.36 & 115.86 \\
2 & 50 & 35 & 79 & 1.99 & 8.06 & 2.17 & 134.46 & 2.52 & 115.86 \\
5 & 50 & 46 & 119 & 1.97 & 8.06 & 2.08 & 134.46 & 2.28 & 115.86 \\
\bottomrule
\end{tabular*}
\caption{Score-matched cost ratios of $H_0$ on the 80 FrontierFinance training tasks. Median and Max summarize each task's largest ratio over its score-matched pairs. ---: no score floor.}
\label{tab:sensitivity}
\end{table}

\paratitle{Other benchmarks and items.}
On FinFIRST~\cite{finfirst}, the best of four runs exceeds the four-run mean by 16.61 on a scale computed from pass rates, so this value cannot be compared with the rubric-scored values above. At the level of rubric items, another run of the same task passes 61\% of the items that a run misses on FrontierFinance and 72\% on \hb{}.

\paratitle{Localization.}
Lost credit is spread across kinds of error. Among 40 attributed failure records drawn from the three benchmarks, 11 concern judgment, 10 source and retrieval, 9 period and version together with definition, 4 citation, 2 tool or environment problems, 1 stopping at the budget, and 1 derivation, while 2 fall under none of these. Tool errors offer limited clues on FinFIRST, because about 24\% of failed runs contain a retrieval error and so do about 24\% of passed runs.

\paratitle{Why attribution is checked.} Evolution records show why every attribution claim is verified by code before it supports a target. Among 68 changes examined, 37\% are invoked during the run but leave the failing step unchanged, and of 40 records that an audit judged fixable, only 8 (20\%) were truly fixable at the step it named.

\section{Proposal Procedure and Experience Ledger}
\label{app:proposal}

\paratitle{Proposer agent.}
Each target receives one proposer agent with its own working copy of the current harness directory. The agent works in rounds of up to four tool actions (8 rounds in the first iteration, 4 in each revision, at most 40 new model calls), in which it reads harness files, loads up to six runs behind the target, asks where two runs first differ, asks fixed, code-checked questions about the runs, and edits, adds, or deletes files. Its prompt states what lies outside the directory, and its requests cannot return text found only in the rubric. Before it answers, it must run one or two trial measurements of the working copy on two training tasks of the target. Its final answer gives the mechanism of the change in general terms, a file-by-file summary, the evidence from the runs, and the risks, or else a reasoned abstention.

\paratitle{Gate, registry, and conflicts.}
A final answer is accepted only if the changed directory passes the acceptance rule of the fixed layer, completes a start-up run with a canned model, has a description that a two-way check finds consistent with its file differences, and has a completed trial run of the exact final directory; a failed gate goes back to the agent for up to two revisions. A problem registry drops a change whose problem already has a live or merged change or has used its attempts, or that edits the same files as a live change with a content-word Jaccard overlap of at least 0.5 between their added lines. A model then compares the added lines with each merged and each live change three times; if all three votes find a contradiction with, or a repeat of, a merged change, the change is rejected, and an overlap with a live change (by a vote majority or a Jaccard overlap of at least 0.25) marks the two mutually exclusive.

\paratitle{Experience ledger.}
Besides the decided changes of Section~\ref{sec:method-ledger}, the ledger lists changes still under evaluation, changes refused before the pool, and earlier abstentions with their reasons. Re-validation outcomes appear only as pass or fail, without the validation-task effect, because every re-validation reuses the same validation tasks. The ledger and the problem registry start empty in every evolution run. Every proposer reads the ledger cut to 8{,}000 characters, with the earlier changes aimed at its own problem kept in full. For the three latest dropped or undecided changes, the proposer also receives \emph{narrowing feedback}: the tasks each change raised and lowered (at most 12 each) and how the failing on-runs ended (no answer, run limit, or wrong answer). Distillation merges causes $\xi_c$ that recur across at least two decided changes on the same link and failure mode into one entry of the distilled experience $\mathcal{X}$, which keeps the decisions behind it, and every proposer reads $\mathcal{X}$, cut to 2{,}000 characters, with the ledger.

\section{Pool Rules}
\label{app:pool}

\begin{figure}[!ht]
\centering
\includegraphics[width=\linewidth]{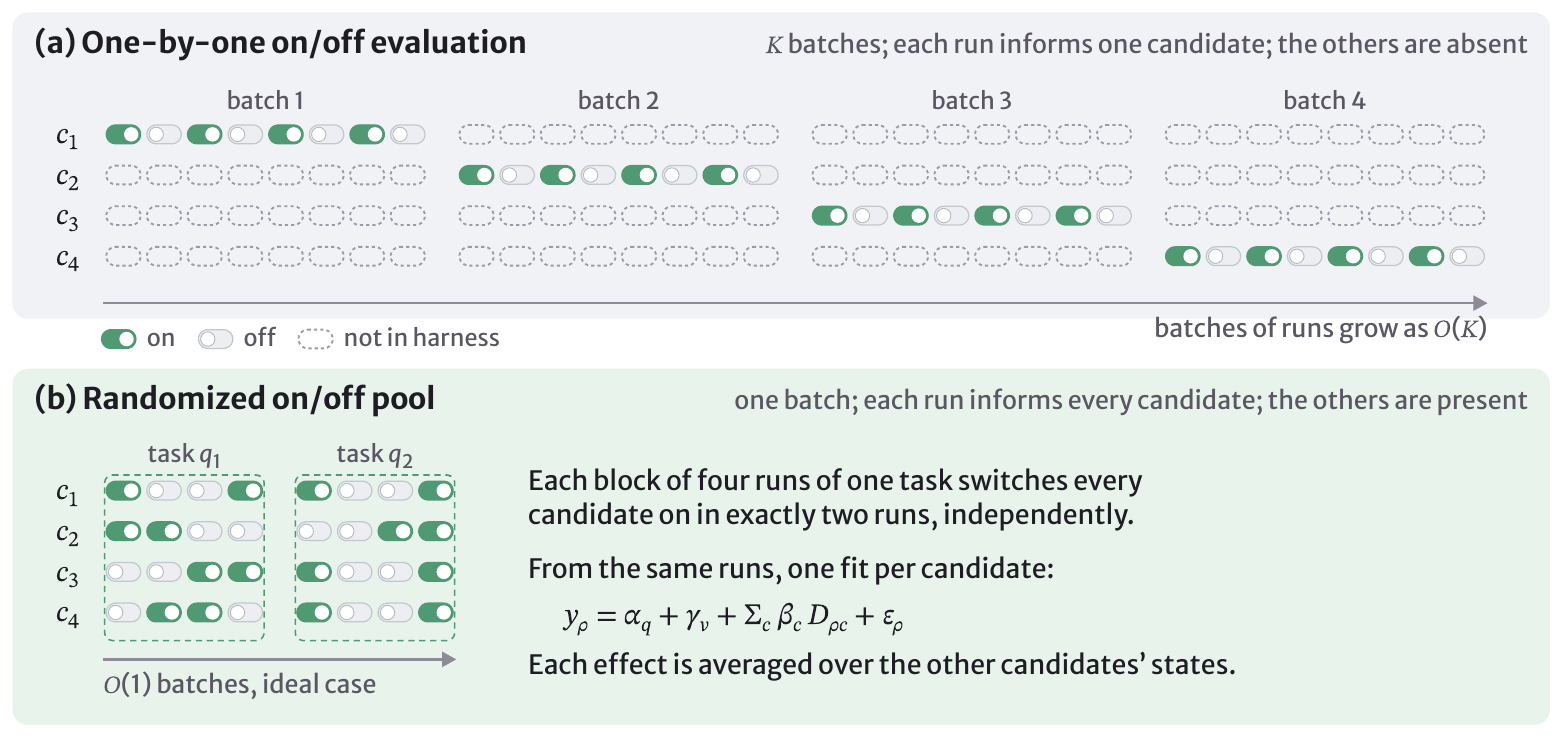}
\caption{One-by-one on/off evaluation (a) versus the randomized on/off pool (b) for $K=4$ candidates (schematic). Each candidate is on in four runs and off in four, but the pool shares all runs and ideally needs $1/K$ as many.}
\label{fig:pool}
\end{figure}

Figure~\ref{fig:pool} contrasts one-by-one on/off evaluation with the randomized on/off pool of Section~\ref{sec:method-pool}. Factorial assignment itself is established~\cite{boxhunter,kohavi}; our claim concerns its use inside an evolution loop.

\paratitle{Assignment.}
The pool samples a training task and runs it in a block of four consecutive runs. For each candidate, a hash of the seed, the block, and the candidate alone chooses one of the six patterns in which it is on in exactly two of the four runs, so assignment is balanced within a task, independent across candidates, and unaffected when another candidate enters or leaves the pool. Mutually exclusive candidates form a group that takes one label per run (all off, or exactly one member on). A newcomer enters the pool only if its edits merge with those of all current members at once, and a change whose added text uses a name that only another change adds is switched on only together with it.

\paratitle{Estimation window.}
The window $W_c$ contains every pool run since $c$ entered the pool in which $c$ was available for assignment and the score is observed, on any harness version that was not rolled back, provided that every change merged after that run's version was switched on in it; those merged changes are then removed from the run's on-set, and the version fixed effect absorbs the version. Pooling runs from before and after a merge assumes that the rebased change keeps its effect on the new harness.

\paratitle{Score and cost rules.}
Let $n_c=|W_c|$. The pool looks at each change after every 200 pool runs in which it was available, starting at 400. A change aimed at score is dropped as harmful if $z_c\leq-1.64$ and as futile if $n_c\geq600$, $z_c<1$, and $(\hat\beta_c-0.02)/\mathrm{SE}_c\leq-1.28$. At $n_c=2{,}000$ it passes level~1 if $z_c\geq1$ and $\hat\beta_c-1.645\,\mathrm{SE}_c>-0.015$, unless the as-of check fails, and otherwise it leaves the pool. For a change aimed at cost, the same regression with $\log\max(C_\rho,10^{-5})$ as the outcome gives the cost effect and its statistic $z^{C}_c$. From $n_c=400$ on, it passes if $z^{C}_c\leq-\nsub{z}{C}$ and its score is non-inferior ($\hat\beta_c-1.645\,\mathrm{SE}_c>-0.02$, and not $z_c\leq-1.96$), where $\nsub{z}{C}$ starts at 2 and is recalibrated after every pass over the pool tasks by permuting on/off labels within tasks to the smallest value in $[0.5,6]$ with false acceptance at most 6.8\%; it leaves the pool at $n_c=2{,}000$.

\paratitle{As-of check.}
Let $A_\rho$ be the number of distinct dates after the question's as-of date that the final answer of run $\rho$ names. The regression is fitted with $A_\rho$ as the outcome, and a change fails the check when its coefficient has $z\geq1.96$ on at least 100 runs. Because longer answers can name more such dates without using future data, the check is measured at an unchanged answer length, with the log answer length added as a covariate.

\paratitle{Shrinkage and what the estimate measures.}
Passing score changes with a positive shrunken estimate proceed to level~2 in descending order of $\tilde\beta_c=\mu_0+\sigma_0^2(\hat\beta_c-\mu_0)/(\sigma_0^2+\mathrm{SE}_c^2)$ with $\mu_0=-0.005$ and $\sigma_0=0.02$, so that a positive estimate with a large standard error does not go first. With interactions, $\beta_c$ is the effect of $c$ averaged over the random states of the other candidates, so it need not equal its effect in the configuration finally merged; level~2 tests each change alone, and the confirmation after a merge of two or more changes tests the merged configuration. The pool also samples the tasks a change was diagnosed and trial-run on, so $\hat\beta_c$ can be optimistic there, which is why level~2 uses validation tasks.

\paratitle{Error rates and power.}
Rather than correcting each look of the score rule, the framework calibrates the level-2 bar by within-task permutation so that at most 2\% of no-effect candidates entering the pool are merged (Appendix~\ref{app:revalidation}). With a within-task standard deviation of 10 points, a window of 2{,}000 runs split evenly between on and off gives a standard error of about 0.45 points, and 117 validation pairs give a paired standard error of about 1.31 points (1.41 points for the 100 FinFIRST pairs). Table~\ref{tab:power} gives the resulting single-look power, before interim drops and task clustering, both of which lower it.

\section{Estimating and Deciding on Candidate Effects}
\label{app:estimation}

This appendix supports Section~\ref{sec:method-pool}. The comparisons are offline replays of the pool runs of the reported evolution run and change none of its decisions.

\paratitle{Replays.}
Each replay takes the real pool runs in their time order, re-draws the on/off labels within every block of four runs, and places eight virtual candidates on them, whose true effects are 0, $+1$, $+2$, or $+3$ points. Effects take one of five shapes: \emph{add} shifts every switched-on run, \emph{jump} raises a run by one 10-point rubric step with some probability, \emph{tail} lifts the worst quarter of runs within a task, \emph{sdjump} concentrates jumps on noisy tasks, and \emph{upper} raises the runs above the task median. Two zero-mean shapes test the composite null: \emph{trade} gains 2 points on switched-on runs but sometimes loses 40, as a crash or time-out would, and \emph{qtrade} gains on quiet tasks and loses on noisy ones. Acceptance bars are calibrated on 1{,}500 null replays and checked on another 1{,}500, where the false-accept rate lies in 1.86--2.22\% for a 2\% target.

\paratitle{Estimand and estimator.}
Let $D\in\{0,1\}$ be $c$'s switch and $q$ the task. Within a block $P(D=1\mid q)=p=1/2$ and $D$ is independent of the potential scores $Y(1),Y(0)$ and of the switches that define $W_c$, so apart from mutually exclusive groups and candidates linked by a requirement, the pool is a blocked $2^K$ factorial design with known assignment. The target is the run-average main effect over the window
\[
\bar\eta=\mathbb{E}[Y(1)-Y(0)]=\textstyle\sum_q w_q\eta_q,\qquad w_q=n_q/n_c,
\]
where $\eta_q$ is task $q$'s mean effect, averaged over the design's distribution of the other switches, and $n_q$ its number of window runs. The coefficient of the regression in Section~\ref{sec:method-pool} is consistent for $\bar\eta$ without an outcome model~\cite{zhaoding} when each task's window runs are half on and half off; where a merge, the window start, or an exclusive group leaves a task unbalanced, it targets the average of $\eta_q$ weighted by $n_qp_q(1-p_q)$, with $p_q$ the share of task $q$'s window runs where $c$ is on, which equals $\bar\eta$ when the effect does not vary across tasks. With the task as the only pre-treatment covariate and known propensity $p=1/2$, the semiparametric efficiency bound~\cite{hahn} is
\[
V^*=\mathbb{E}\Bigl[\tfrac{s_1^2(q)}{p}+\tfrac{s_0^2(q)}{1-p}\Bigr]+\operatorname{Var}(\eta_q),
\]
where $s_d^2(q)$ is the within-task variance of $Y(d)$, and the stratified difference in means attains it among estimators that assume nothing about the effect's shape. Answer length and time-outs are post-treatment, so they cannot serve as covariates.

\paratitle{Estimators that change the estimand.}
A Huber M-estimator targets a location that equals $\bar\eta$ only under a pure shift, and an estimator with task weights $\omega_q$ targets $\eta_\omega=\sum_q n_q\omega_q\eta_q/\sum_q n_q\omega_q$, biased by $\operatorname{Cov}_n(\omega,\eta)/\mathbb{E}_n[\omega]$. If a candidate's true average effect is zero or negative but such an estimator's own target is positive, the estimator accepts it with probability tending to 1 as runs grow, however its bar is calibrated at the exact null. Table~\ref{tab:composite-null} shows this at finite size, where only OLS stays at or below 2\% in both shapes. The real candidate j2-framing-facet-plan has this shape: on 1{,}004 runs its estimate is $+0.56$ points ($z=0.48$) with OLS but $+2.18$ ($z=2.67$) with Huber, which would have accepted it at run 600.

\begin{table}[!ht]
\centering
\small
\begin{tabular*}{\linewidth}{@{\extracolsep{\fill}}lcc}
\toprule
Statistic and rule & \emph{trade}, mean 0 & \emph{qtrade}, mean 0 \\
\midrule
OLS, fixed-bar rule & 0.019~\textpm~0.004 & 0.014~\textpm~0.004 \\
OLS, alpha-spending rule & 0.015~\textpm~0.003 & 0.007~\textpm~0.002 \\
Huber, fixed-bar rule & 0.115~\textpm~0.012 & 0.034~\textpm~0.004 \\
Huber, alpha-spending rule & 0.098~\textpm~0.011 & 0.034~\textpm~0.006 \\
Weighted (headroom, leave-one-out), alpha-spending rule & 0.032~\textpm~0.006 & 0.309~\textpm~0.014 \\
Weighted (empirical Bayes), alpha-spending rule & 0.022~\textpm~0.005 & 0.158~\textpm~0.012 \\
\bottomrule
\end{tabular*}
\caption{Acceptance rates of zero-mean candidates under a 2\% bar calibrated at the exact null, \textpm{} bootstrap SE over 40 recalibrations. The realized mean of \emph{qtrade} is $-0.19$ points.}
\label{tab:composite-null}
\end{table}

\paratitle{Alpha-spending rule.}
Keeping the OLS estimator, we also compare the decision rule. Looks are at $n_k=400,600,\dots,2{,}000$ window runs, and a Lan--DeMets spending function of O'Brien--Fleming type~\cite{landemets,obf}, calibrated by permutation to $\alpha=0.0203$, fixes the bars $u=(5.06,4.08,3.50,3.11,2.82,2.60,2.43,2.28,2.16)$; a candidate stops as futile when its predictive probability of ending above $u_9$ falls below 0.05. Table~\ref{tab:alpha-spend} compares it with the fixed level-1 bars recalibrated to the same 2\% rate. Most of the gain comes from removing the fixed-bar rule's 2-point futility margin. The price is 138 more runs per no-effect candidate (678 to 816) and later acceptance, and on \emph{upper} it is slightly lower ($0.454$ against $0.487$). A betting e-process~\cite{ramdas} gives an anytime-valid backstop, with a false-accept rate of $0.0106\pm0.0009$ at $\alpha=2\%$, and augmented inverse-propensity weighting matches OLS at the fixed design.

\begin{table}[!ht]
\centering
\small
\begin{tabular*}{\linewidth}{@{\extracolsep{\fill}}lccccc}
\toprule
Rule (2\% false accept) & \emph{add} & \emph{jump} & \emph{tail} & \emph{sdjump} & \emph{upper} \\
\midrule
Fixed-bar rule (2{,}000 runs) & 0.672 & 0.596 & 0.622 & 0.588 & 0.487 \\
Alpha-spending rule (2{,}000 runs) & 0.807 & 0.697 & 0.873 & 0.709 & 0.454 \\
Paired SE of difference & \textpm0.011 & \textpm0.012 & \textpm0.015 & \textpm0.014 & \textpm0.011 \\
\bottomrule
\end{tabular*}
\caption{Acceptance rate of a true $+2$-point candidate in the replays, with both rules calibrated to a 2\% false-accept rate and using the same OLS estimator.}
\label{tab:alpha-spend}
\end{table}

\section{Re-Validation, Merging, and Rollback}
\label{app:revalidation}

\paratitle{Level-2 rule.}
A change aimed at score is admitted at level~2 by a combined rule. It combines the change's level-1 decision statistic $z_c$ from the pool with the task-clustered paired statistic $z$ of its re-validation:
\[
Z_c=\frac{z_c+z}{\sqrt{2}}\geq\kappa,\qquad \bar{\Delta}>-0.02,\qquad n\geq\nsub{n}{min}=50,
\]
where $\bar\Delta$ is the mean paired validation difference over the $n$ pairs. The two statistics come from disjoint tasks, but $z_c$ is selected, because every change that reaches level~2 has $z_c\geq1$, so a fixed normal quantile would not hold its nominal rate. The bar is therefore $\kappa=\max(1.45,\,\kappa_{\mathrm{cal}})$, where $\kappa_{\mathrm{cal}}$ is the smallest bar whose null merge rate, taken over every no-effect candidate entering the pool, is at most 2\%. This rate is estimated on the run's own data by within-task permutation of on/off labels and recomputed at each recalibration of the pool. Level~2 tests one change at a time, most promising first, so its cost grows with the number of level-1 passes, not with $K$.

\paratitle{Power.}
As a reference we consider the \emph{separate test}, which admits a change if $z\geq1.645$ on at least 50 pairs. By the design calculation of Table~\ref{tab:power}, a true effect of 2 points passes level~1 with probability above 0.99 but the separate test with probability about 0.45, and the separate test reaches 80\% power only at about 3.3 points. This low power motivated the combined rule. In a synthetic design simulation of both levels at the same numbers of runs, a true effect of 1.5 points is merged with probability about 0.12 under the separate test and about 0.56 under the combined rule, at null merge rates of about 0.25\% and 2\%.

\begin{table}[!ht]
\centering
\small
\begin{tabular}{lcccc}
\toprule
& \multicolumn{4}{c}{True effect (points)} \\
\cmidrule(lr){2-5}
Level & 0.5 & 1 & 2 & 3 \\
\midrule
Level~1 (2{,}000 runs, $z_c\geq1$) & 0.55 & 0.89 & \textgreater\,0.99 & \textgreater\,0.99 \\
Level~2, FrontierFinance (117 pairs) & 0.10 & 0.19 & 0.45 & 0.74 \\
Level~2, FinFIRST (100 pairs) & 0.10 & 0.17 & 0.41 & 0.68 \\
\bottomrule
\end{tabular}
\caption{Single-look design power of the two admission levels, assuming independent runs with the within-task standard deviation of $H_0$ (10 points) and the separate level-2 test.}
\label{tab:power}
\end{table}

\paratitle{Paired statistic.}
Each validation task receives $\nsub{R}{val}=\max(3,\lceil100/|\mathcal{Q}^{\mathrm{val}}|\rceil)$ repetitions under each arm ($\nsub{R}{val}=3$, or 117 pairs, on the 39 FrontierFinance validation tasks; $\nsub{R}{val}=5$, or 100 pairs, on the 20 FinFIRST validation tasks), and runs are paired by task and repetition to give differences $\Delta_i=y_i^{\mathrm{on}}-y_i^{\mathrm{off}}$. With $\bar{\Delta}$ their mean over $n$ pairs, $\Pi_q$ the pairs of task $q$, and $G$ the number of validation tasks with a usable pair,
\[
\mathrm{SE}^2=\frac{G}{G-1}\,\frac{1}{n^2}\sum_{q}\Bigl(\sum_{i\in\Pi_q}(\Delta_i-\bar{\Delta})\Bigr)^2,\qquad z=\frac{\bar{\Delta}}{\mathrm{SE}}.
\]
A change aimed at cost is re-validated alone on log-cost differences by the same formula and admitted if $z^{C}\leq-1.645$ while its score satisfies $\bar{\Delta}-1.645\,\mathrm{SE}>-0.02$.

\paratitle{Reused validation tasks.}
The same validation tasks serve every re-validation and confirmation of an evolution run, so the reported scores come from the test tasks, which no stage of evolution touches. Selection on the validation tasks is held down because the ledger reports a failed re-validation without its validation-task effect, so proposers cannot tune a change to it.

\paratitle{Confirmation after merging.}
When one commit merges two or more changes, the merged harness and its predecessor are compared on 100 paired runs of validation tasks while evolution continues on the merged version. If there are at least 20 usable pairs and $z\leq-1.64$, the run restores the predecessor's files as a new version; pool runs of the rolled-back version leave every fit, decisions taken on it are revoked and their changes requeued, and its evidence is re-diagnosed. A change merged alone is not confirmed. By Table~\ref{tab:power}, the confirmation rolls back a 2-point loss from interaction with probability about 0.41 and a 3-point loss with about 0.68, so it guards the merged harness against the large interaction losses that matter most, while each change has already passed its own level-2 test.

\section{Experimental Protocol}
\label{app:protocol}

\paratitle{Benchmarks and splits.} In all three benchmarks an agent must retrieve financial documents over several turns, read and convert figures, and write an answer that rests on the right source, reporting period, and definition.
FrontierFinance~\cite{frontierfinance} is our main benchmark. It has 220 tasks under the CC-BY-4.0 license, and each answer is graded against a list of rubric items, so a run receives partial credit.
FinFIRST~\cite{finfirst} tests financial information retrieval, sourcing, and traceability; each answer is graded by the benchmark's official grader, and the score is the pass rate scaled to 0--100.
\hb{}~\cite{hedgebench} contains hard, realistic financial reasoning tasks, each graded against its own rubric, and the score is again the share of satisfied rubric items.
Each benchmark is split into three disjoint sets. \emph{Training tasks} are the only tasks that diagnosis, proposal, and the randomized on/off pool may sample. \emph{Validation tasks} are used during evolution only for the paired re-validation and for the confirmation after a merge; the method never diagnoses or proposes from them. \emph{Test tasks} are never seen during the evolution run and are evaluated only after it stops, and all held-out results come from them. On FrontierFinance we use 80 training, 39 validation, and 101 test tasks; FinFIRST has 123 tasks, split into 80 training, 20 validation, and 23 test tasks. The \hb{} split is 43 training, 20 validation, and 39 test tasks, split by company so that no test company is seen during evolution. Each test task receives three runs per method, from which Mean@3 and Best@3 are computed.

\paratitle{Metrics.} The \emph{score} of a run is its share of passed rubric items, scaled to 0--100. Mean@3 and Best@3 are the mean and the highest score of a test task's three runs, averaged over tasks; USD is the mean model cost per run, and Time (h) is the wall-clock hours an evolution run needs to decide all of its candidate changes. Differences between harnesses are reported in points. Where token counts are compared (Appendix~\ref{app:evidence}), they are uncached input plus output tokens, because cached input can dominate the total: in one pair of identical-score runs, total tokens including cache differ 134$\times$, whereas uncached input plus output differ 8.06$\times$ on that same pair.

\paratitle{Models.} The backbone models, which answer every task, are \glm{} and DeepSeek-V4.1-Flash. In both settings \glm{} makes every model call of the method (attribution, audit, decision analysis, diagnosis, proposal, conflict voting, and description checking). All model calls use the provider's default sampling with reasoning on and at most 16{,}000 output tokens per call. All evolution and test runs are graded by \glm{} using each benchmark's official grading prompt.

\paratitle{Baselines.} \emph{Vanilla} is the unmodified starting harness $H_0$: the Pi agent loop~\cite{pi} with built-in tools for shell commands, file reading and editing, web search, web-page visits, financial data commands, and reading saved evidence, all reaching the outside only through the fixed tool bridge.
\emph{Finance Agent v2}~\cite{valsfa} is the open-source financial agent harness of Vals AI, which we run without changes on every benchmark with the same data and search tools behind the fixed tool bridge.
\emph{\shname{}}~\cite{selfharness} evolves the harness by targeted modifications that address weaknesses seen in failed runs; one epoch is one round over all training tasks. We reimplement it on the same frozen boundary, models, and splits. On the partial-credit benchmarks, FrontierFinance and \hb{}, it needs a pass rule, so a run counts as failed when it scores below 60 points.

\paratitle{Budget and evolution steps.} Every evolving method starts from $H_0$, sees the same training tasks, and runs three epochs over them (Appendix~\ref{app:config}). We set $\nsub{n}{batch}$ to half the training tasks. Figure~\ref{fig:rsi-trajectory} plots \shname{} after each epoch and \methodname{} after each commit on a common evolution-step axis. Absolute scores and costs are not averaged across benchmarks; the average relative gain in Section~\ref{sec:exp-main} is the mean of the per-benchmark relative gains.

\section{Additional Results}
\label{app:results}

\paratitle{Trajectory across commits.}
Figure~\ref{fig:rsi-trajectory} plots the FrontierFinance test score (\glm{}) across the evolution steps of \methodname{} and the epochs of \shname{}. \methodname{} passes \shname{} at commit 1 and overtakes Finance Agent v2 (52.63) at commit 3, rising from 45.49 to 55.69 (+12.3\% over \shname{} at 49.57), whereas \shname{} levels off after epoch 2 once its targeted modifications stop finding failures that a pass rule can expose.

\subsection{Evaluation Cost of the Pool: Details}
\label{app:pool-cost}
\begin{figure}[!ht]
\centering
\includegraphics[width=0.92\linewidth]{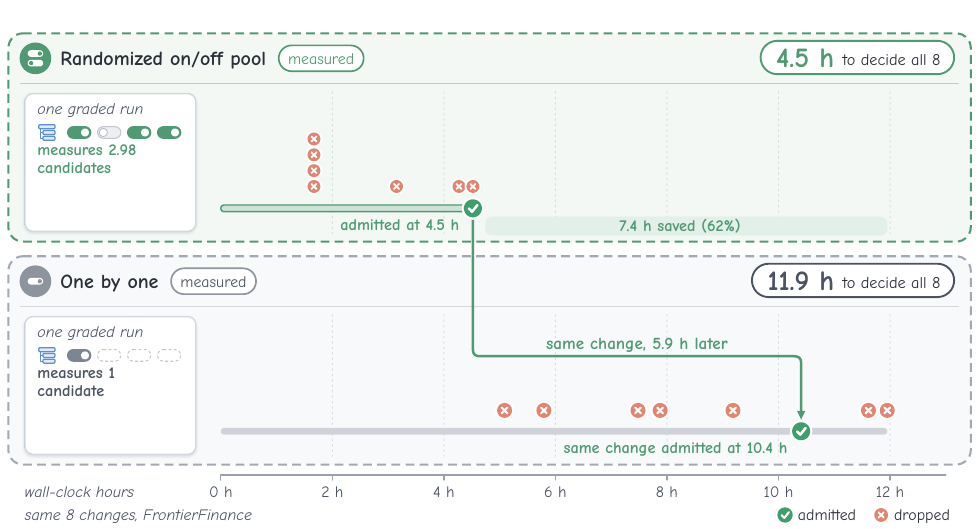}
\caption{Time to decide the same eight changes on FrontierFinance: randomized on/off pool (top) vs.\ one by one (bottom).}
\label{fig:throughput}
\end{figure}

We compare the pool with \emph{one-by-one on/off evaluation}, in which every candidate gets its own runs with the change on and its own runs with it off (Figure~\ref{fig:pool}a). On FrontierFinance, the same eight candidates were evaluated on the 80 training tasks twice, once one by one and once in the randomized on/off pool (Figure~\ref{fig:throughput}). One-by-one times are those recorded for each candidate, and the pool's times come from replaying the sequential rule on the recorded completion times of its runs.

One-by-one evaluation tested the candidates in sequence with 2{,}600 graded runs in all. The pool ran 1{,}868 graded runs in which each run switched on 2.98 candidates on average. Its decision times come from applying the sequential rule to these runs in the order they finished. Both procedures admit the same candidate and drop the other seven. The pool drops four candidates within 1.67 hours and decides all eight in 4.52 hours, whereas one-by-one evaluation needs 11.95 hours, so the pool uses 62.2\% less time and 28.2\% fewer graded runs. The pool dominates evaluation cost because only the few candidates that pass level~1 reach re-validation and confirmation.

\subsection{Admission Analysis}
\label{sec:exp-admission}

Level~2 can stop a change whose pool estimate is not reproduced on validation tasks. In one evolution run on \hb{}, an added turn that asks for the counterparty's view gains 3.05 points in the pool but only 0.49 points on validation tasks, and is not admitted. The two levels thus filter out pool estimates that ride on the training tasks and keep changes whose gain carries over to unseen tasks.

\subsection{Analysis}
\label{sec:exp-analysis}

\paratitle{How much of the training set the contrasts cover.} Under $H_0$, by the score patterns of Table~\ref{tab:patterns} on the first four runs, 37 of the 80 FrontierFinance training tasks are high-spread and yield run contrasts, 23 are low-best and take the single-run route, 11 are flat, and 9 are uniformly high and yield no record; 7 of the 23 low-best tasks have $\spread_q\geq\delta$. Fewer than half of the training tasks thus start with a run contrast, while item contrasts supply additional contrast pairs on the remaining tasks. Contrasts therefore supply most of the repair signal, because the tasks that yield them are exactly those on which the harness sometimes succeeds and the reference run shows what a fix must restore.

\section{Complete Evolved Designs for Financial Agent Harnesses}
\label{app:takeaways}

Table~\ref{tab:takeaways} summarizes the complete 15-item catalog of evolved designs for financial agent harnesses, expanding on the highlights in Section~\ref{sec:exp-takeaways}.

\begin{table}[!ht]
\centering
\footnotesize
\setlength{\tabcolsep}{3.5pt}
\caption{Complete design takeaways for financial agent harnesses evolved by \methodname{}.}
\label{tab:takeaways}
\label{tab:takeaways-catalog}
\begin{tabularx}{\linewidth}{@{}>{\raggedright\arraybackslash}p{1.65cm}>{\raggedright\arraybackslash}p{3.45cm}>{\raggedright\arraybackslash}X>{\raggedright\arraybackslash}p{5.15cm}@{}}
\toprule
\rowcolor{tabhead}\textbf{Component} & \textbf{Design Takeaway} & \textbf{Failure / Waste Addressed} & \textbf{Mechanism} \\
\midrule
\textbf{Tool}
  & Company snapshot & Company facts assembled from scattered web searches in every run; figures mixed across periods or currencies & One overview command per issuer that queries prices, technicals, statements, and recent events in parallel, with figures tagged by fiscal year, period, and reported currency \\
  \addlinespace[2pt]
  & Ticker mapping & Hand-typed codes in each tool's own format (country suffixes, bare symbols, SEC identifiers); a wrong code returns empty rows without an error & Identifies each security by stock code plus listing exchange (e.g., MET.NYSE), translates it to each tool's format, and rejects unknown codes \\
  \addlinespace[2pt]
  & Point-in-time archival fetch & Live revised data or secondary sources read instead of the as-of record & Enforces as-of cutoffs inside retrieval by fetching archived page snapshots dated on or before the question date \\
  \addlinespace[2pt]
  & Complete disclosure inventory & Premature ``not disclosed'' claims or open-ended search loops after one missed query & Lists an issuer's full filing/disclosure index upfront so negative checks are bounded and verifiable \\
\midrule
\textbf{Sandbox}
  & Pre-normalized storage \& structured readers & Context bloat from raw filing dumps; unreadable scanned tables, charts, or one-line JSON & Normalizes filings at sandbox start into compact readable text/tables with structured extraction readers \\
  \addlinespace[2pt]
  & Sharded resumable batch executor & Concurrency storms ($\text{main}\times\text{sub}\times\text{API}$) and lost progress on timed-out market scans & Bounds concurrency and atomically records finished shards so a timed-out scan resumes where it stopped \\
  \addlinespace[2pt]
  & Programmatic derivation scripts & Mental-arithmetic slips and silent mixing of restated vs.\ as-published series & Executes ratio and delta math in sandboxed code pinned to explicit filing vintages \\
\midrule
\textbf{Skill}
  & Top-down attribution funnel \& temporal causality & Bottom-up headline confirmation bias, peer-diversion misread, and post-move causal leakage & Macro $\to$ Sector/Peers $\to$ Target funnel; asset-class pricing drivers; period-aligned causality \\
  \addlinespace[2pt]
  & Wide-search coverage ledger & Conflating fetch failures with rejections; extrapolating partial scans to the full market & Explicitly accounts for the target universe across verified matches, exclusions, pending checks, missing data, and fetch failures \\
  \addlinespace[2pt]
  & Parts-to-evidence pre-write inventory & Sub-questions omitted when synthesizing long multi-document rollouts & Maps every requested deliverable to retrieved evidence before drafting begins \\
\midrule
\textbf{Middleware}
  & Deterministic pre-write provenance gate & Unresolvable citations, unsupported quotes, and uncomputed derived figures & Host-side code verifies cited paths, verbatim figures, and recomputed formulas before a draft is committed \\
  \addlinespace[2pt]
  & Exclusionary-attribution interceptor & Absence-of-evidence claims (``no announcement found, thus not earnings-driven'') & Host check sends back drafts with unsupported negative causal claims \\
\midrule
\textbf{Subagent}
  & Fresh-context reviewer separate from writer & Retrieved facts present in tool outputs yet omitted from the final answer & Delegates draft auditing to a separate subagent in a clean context window over question, evidence, and draft \\
\midrule
\textbf{Flow}
  & Tool-free final revision & Late search calls importing post-as-of facts while auditing a draft & Restricts final revision to a single tool-free pass over already-collected evidence \\
  \addlinespace[2pt]
  & Two-phase research-to-memo transition & Tail retrieval loops burning tokens until timeout and delivering no final answer & Enforces budget-aware wrap-up: write an initial memo early and strip search tools before deadline \\
\bottomrule
\end{tabularx}
\end{table}

\FloatBarrier
\section{Case Study of an Evolved Change}
\label{app:nashharness}

\begin{figure}[htbp]
\centering
\includegraphics[width=\linewidth]{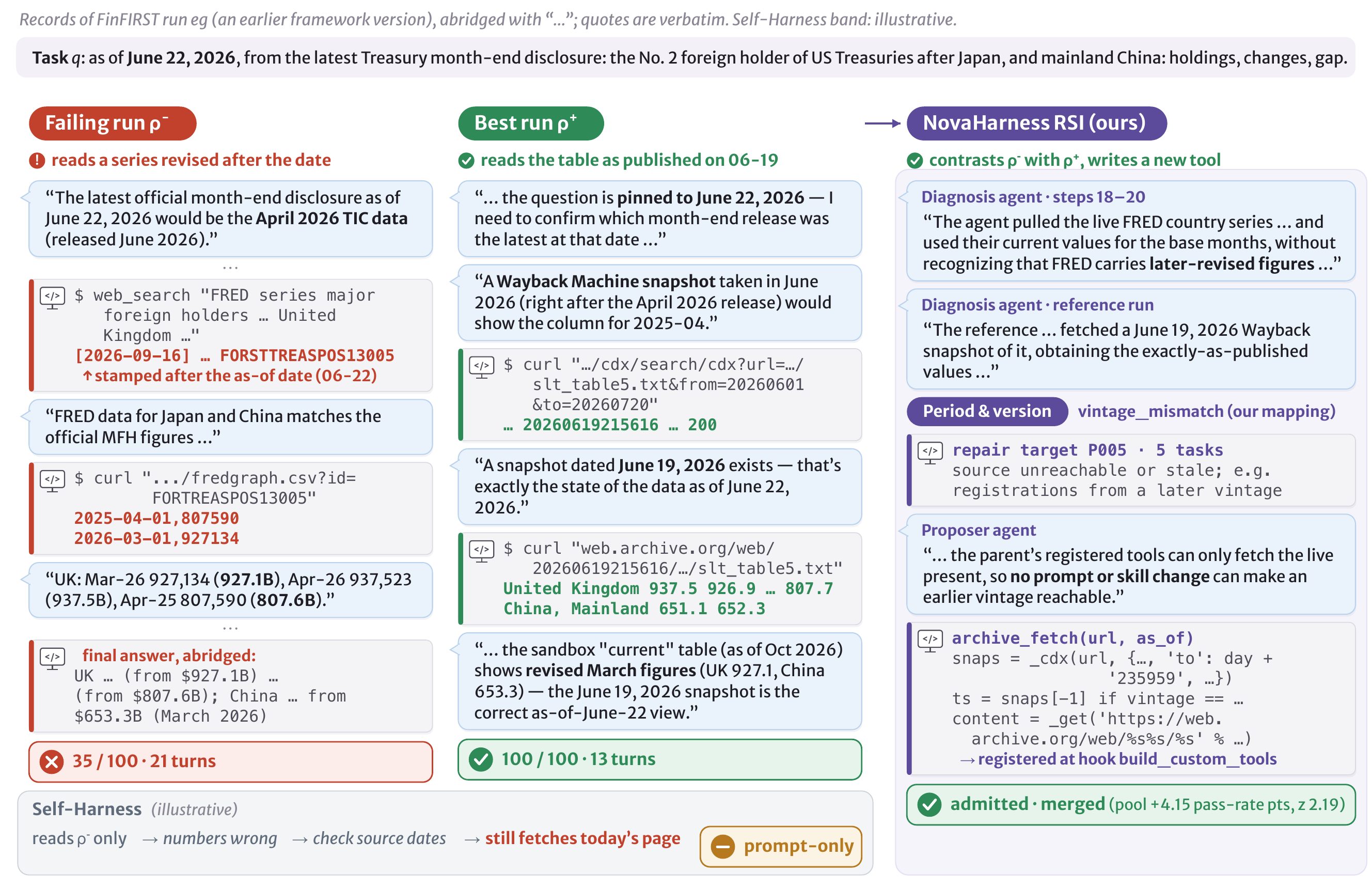}
\caption{Score case. The same FinFIRST task appears as three transcripts. The failing run reads a later-revised series, while the best run reads an archived table as of the question date. Our framework turns this contrast into a new tool.}
\label{fig:casestudy2}
\end{figure}

Each evolution run merges kept changes onto $H_0$ in commit order (e.g., the six FrontierFinance commits in Figure~\ref{fig:rsi-trajectory}). Figure~\ref{fig:casestudy2} traces how one such change---point-in-time archival retrieval---arose during a FinFIRST evolution run (where the underlying diagnosis label \texttt{vintage\_mismatch} maps to the \emph{Period and version} link of Table~\ref{tab:taxonomy}). A failing run read a data series revised after the question date, while the task's best run read the table as published. Because no prompt change can reach an earlier version of a page, the proposer evolved an archival-fetch tool that queries page snapshots as of the question date.

\FloatBarrier
\section{Configuration}
\label{app:config}

Table~\ref{tab:config} lists the settings of the \methodname{} evolution run on FrontierFinance, read from its frozen configuration file or, where the file does not override them, from the framework defaults.

{\footnotesize\sffamily
\setlength{\LTcapwidth}{\linewidth}\setlength{\LTpre}{\bigskipamount}
\begin{longtable}{@{}>{\raggedright\arraybackslash}p{4.2cm}>{\raggedright\arraybackslash}p{\dimexpr\linewidth-4.2cm-2\tabcolsep\relax}@{}}
\toprule
Setting & Value \\
\midrule
\endfirsthead
\multicolumn{2}{@{}l}{\textit{Table~\ref{tab:config}, continued}} \\
\toprule
Setting & Value \\
\midrule
\endhead
\midrule\multicolumn{2}{r@{}}{\textit{continued on the next page}}\\
\endfoot
\bottomrule\noalign{\vskip 5pt}
\caption{Settings of the \methodname{} evolution run on FrontierFinance with \glm{} as the backbone model.}\label{tab:config}\\
\endlastfoot
\multicolumn{2}{@{}l}{\textit{Models and data}} \\*
Target, method-side, and grader model & \glm{} \\
Seed & 20261030 \\
Training / validation / test tasks & 80 / 39 / 101 \\
Stopping rule; sandboxes & 3 epochs over the training tasks; 24 (6 for proposer trials while a step needs them, the rest split evenly between diagnosis and pool) \\
\midrule
\multicolumn{2}{@{}l}{\textit{Part 1: contrastive diagnosis and change proposal}} \\*
Runs per training task ($m$) & 4, plus 4 more when a task shows too little spread \\
Mini-batch ($\nsub{n}{batch}$) & 40 diagnosed tasks (half the training set); only the latest queued step runs \\
Run contrasts & spread threshold $\delta=0.15$ (15 points); low-best below $\nsub{b}{low}=0.5$ (50 points); uniformly high at $\nsub{b}{high}=0.9$ (90 points); up to 2 failing runs per task \\
Item contrasts & on; up to 3 items per task; item text not passed to the proposer \\
Attribution & one-shot hypothesis tested by an agent; refuted harness hypotheses kept as disputed \\
Decision analysis & fallback targets on at least 3 tasks with adjusted Rand index at least 0.5 \\
Cost contrasts & score gap at most 2 points; cost index ratio at least 1.5; one model call; named steps at least 20\% of the ledger-estimated USD gap; no score floor; all-pass tasks included; not placed on the chain \\
Evidence-chain localization & taxonomy v1 (7 links, 3 categories, 32 modes); one diagnosis sample per record; 1 tool round of up to 4 trajectory-tool calls; executable predicate with one repair \\
Audit & 6 rounds $\times$ 5 actions, at most 12 new model calls \\
Target threshold & cell: $\nsub{n}{sup}(N)=\max(3,\min(5,\lceil0.15N\rceil))$ tasks of the current evidence; fallback: decision clusters, then harness-component problems (primary cause on at least 3 tasks); at most 12 targets per step \\
\midrule
\multicolumn{2}{@{}l}{\textit{Part 1, continued: change proposal}} \\*
Proposer & one agent per target; may abstain; a declined problem waits 2 steps \\
Agent budget & 8 rounds of 4 actions, 4 rounds per revision, at most 40 new model calls \\
Trials and revisions & 1 to 2 trials of 2 target tasks (one of the final copy required); up to 2 revisions after a failed gate \\
Registry & at most 3 tested attempts and 6 changes per problem \\
Experience ledger shown & up to 8{,}000 characters: changes under evaluation, then newest first, older entries short; own problem's earlier changes in full; re-validation pass or fail only \\
Narrowing feedback & tasks raised and lowered by the 3 latest dropped or undecided changes, at most 12 tasks each \\
Distilled experience & one model call after each decision merges causes shared by at least 2 changes into one entry; up to 2{,}000 characters shown to the proposer, after the ledger \\
Registry duplicates & same file set and added-line Jaccard at least 0.5; problem with a live or merged change \\
Conflict check & 3 votes (reject if all three find a contradiction with, or repeat of, a merged change); exclusive on majority or word overlap $\geq0.25$ \\
\midrule
\multicolumn{2}{@{}l}{\textit{Part 2: evaluation (pool and admission)}} \\*
Pool capacity; block size & $\nsub{n}{pool}=8$; $\nsub{n}{block}=4$ (each candidate outside exclusive groups and requirements on in 2 of 4; an exclusive group takes one label per run); entry only if all members merge; culprit eviction, requeued at most twice \\
Looks & every $\nsub{n}{fit}=200$ runs in which the candidate was available, from 400 such runs; score and cost decisions at $\nsub{n}{dec}=2{,}000$ window runs \\
Early drop & harmful at $\nsub{z}{drop}=-1.64$; futile after $\nsub{n}{fut}=600$ runs if $(\hat\beta-0.02)/\mathrm{SE}\leq-1.28$ (score candidates only when also $z_c<1$) \\
Level 1 (score) & $z\geq1$ and $\hat\beta-1.645\,\mathrm{SE}>-0.015$; shrinkage prior $\mathcal{N}(-0.005,0.02^2)$ \\
Level 1 (cost) & log-USD effect $z^{C}\leq-\nsub{z}{C}$, $\nsub{z}{C}$ configured at 2, permutation-recalibrated in $[0.5,6]$ to $\leq$6.8\% false acceptance after each pass; score margin 0.02; futility margin 0.1 log units \\
Guards & as-of check on distinct post-as-of dates in the final answer ($z\geq1.96$, at least 100 runs; measured at unchanged log answer length); overall-score veto ($z_c\leq-1.96$) for cost candidates \\
Level 2 (re-validation) & $\nsub{R}{val}=3$ runs per validation task; at least 50 pairs; one change per bundle, one re-validation at a time; $(z_c+z)/\sqrt{2}\geq\max(1.45,\kappa_{\mathrm{cal}})$ ($\kappa_{\mathrm{cal}}$: at most 2\% merges of no-effect candidates) and validation effect $>-2$ points \\
Merge & as soon as no re-validation is running \\
Confirmation after merging & when one commit merges at least 2 changes; 100 pairs (at least 20 usable); roll back at $z\leq-1.64$; runs while evolution continues \\
Staleness & before each step, every task not uniformly high from an older version is re-diagnosed; priority re-queue after a commit: problem support or tags, score shift at least 0.25 (25 points) with $|z|\geq1.96$, more than 2 versions old, or drift on at least 6 pool runs; when the diagnosis queue and the pool are both empty, below-full-score all-off pool runs of the current harness are attributed (at most 40 tasks and 2 runs per task) \\
\end{longtable}}

\FloatBarrier

\begin{thebibliography}{99}
\bibitem{finrobot} Hongyang Yang et al. FinRobot: An Open-Source AI Agent Platform for Financial Applications using Large Language Models. arXiv:2405.14767, 2024.
\bibitem{finfirst} Wenqing Wang et al. FinFIRST: Benchmarking Search Agents for Financial Information Retrieval, Sourcing and Traceability. arXiv:2609.25192, 2026.
\bibitem{hedgebench} Eric Cho et al. Hedge-Bench: Benchmarking Agents on Hard, Realistic Tasks Pertaining to Financial Reasoning. arXiv:2606.03918, 2026.
\bibitem{frontierfinance} Yuhao Zhang et al. FrontierFinance: A Challenging Benchmark for Measuring Frontier Intelligence of Finance Agents. arXiv:2608.11683, 2026.
\bibitem{agenticfinbench} Shu Zhou et al. AgenticFinBench: Benchmarking Financial Agents on Diverse Tasks from Real-World Requests. arXiv:2611.04813, 2026.
\bibitem{metaharness} Yoonho Lee et al. Meta-Harness: End-to-End Optimization of Model Harnesses. arXiv:2603.28052, 2026.
\bibitem{selfharness} Hangfan Zhang et al. Self-Harness: Harnesses That Improve Themselves. arXiv:2606.09498, 2026.
\bibitem{rho} Wenbo Pan et al. Evolving Agents in the Dark: Retrospective Harness Optimization via Self-Preference. arXiv:2606.05922, 2026.
\bibitem{modularrsi} Siwei Wu et al. ModularRSI: Modular and Generalizable Recursive Harness Self-Improvement. arXiv:2609.14857, 2026.
\bibitem{valsfa} Vals AI. Finance Agent v2. \url{https://github.com/vals-ai/finance-agent-v2}, 2026.
\bibitem{bloomberggpt} Shijie Wu et al. BloombergGPT: A Large Language Model for Finance. arXiv:2303.17564, 2023.
\bibitem{finqa} Zhiyu Chen et al. FinQA: A Dataset of Numerical Reasoning over Financial Data. In \emph{EMNLP}, 2021.
\bibitem{convfinqa} Zhiyu Chen et al. ConvFinQA: Exploring the Chain of Numerical Reasoning in Conversational Finance Question Answering. In \emph{EMNLP}, 2022.
\bibitem{docfinqa} Varshini Reddy et al. DocFinQA: A Long-Context Financial Reasoning Dataset. In \emph{ACL}, 2024.
\bibitem{financebench} Pranab Islam et al. FinanceBench: A New Benchmark for Financial Question Answering. arXiv:2311.11944, 2023.
\bibitem{fincon} Yangyang Yu et al. FinCon: A Synthesized LLM Multi-Agent System with Conceptual Verbal Reinforcement for Enhanced Financial Decision Making. In \emph{NeurIPS}, 2024.
\bibitem{tradingagents} Yijia Xiao, Edward Sun, Di Luo, and Wei Wang. TradingAgents: Multi-Agents LLM Financial Trading Framework. arXiv:2412.20138, 2024.
\bibitem{reflexion} Noah Shinn et al. Reflexion: Language Agents with Verbal Reinforcement Learning. In \emph{NeurIPS}, 2023.
\bibitem{dspy} Omar Khattab et al. DSPy: Compiling Declarative Language Model Calls into Self-Improving Pipelines. In \emph{ICLR}, 2024.
\bibitem{textgrad} Mert Yuksekgonul et al. TextGrad: Automatic ``Differentiation'' via Text. arXiv:2406.07496, 2024.
\bibitem{gepa} Lakshya A Agrawal et al. GEPA: Reflective Prompt Evolution Can Outperform Reinforcement Learning. arXiv:2507.19457, 2025.
\bibitem{gptswarm} Mingchen Zhuge et al. GPTSwarm: Language Agents as Optimizable Graphs. In \emph{ICML}, 2024.
\bibitem{adas} Shengran Hu, Cong Lu, and Jeff Clune. Automated Design of Agentic Systems. In \emph{ICLR}, 2025.
\bibitem{aflow} Jiayi Zhang et al. AFlow: Automating Agentic Workflow Generation. In \emph{ICLR}, 2025.
\bibitem{dgm} Jenny Zhang, Shengran Hu, Cong Lu, Robert Lange, and Jeff Clune. Darwin G\"odel Machine: Open-Ended Evolution of Self-Improving Agents. arXiv:2505.22954, 2025.
\bibitem{guiharvest} Geyi Yang et al. GUI-HARVEST: Self-Improving GUI Agents through Evidence-Driven Harness Evolution. arXiv:2610.00948, 2026.
\bibitem{harnesspro} Zhuoshi Pan et al. HarnessPro: Recursive Harness Self-Improvement with Pareto Optimization for Performance-Cost Trade-offs. arXiv:2610.26770, 2026.
\bibitem{pi} Earendil Works. pi: AI agent toolkit and coding agent CLI. \url{https://github.com/earendil-works/pi}, 2026.
\bibitem{boxhunter} George E. P. Box, J. Stuart Hunter, and William G. Hunter. \emph{Statistics for Experimenters: Design, Innovation, and Discovery}. 2nd ed., Wiley, 2005.
\bibitem{kohavi} Ron Kohavi, Diane Tang, and Ya Xu. \emph{Trustworthy Online Controlled Experiments: A Practical Guide to A/B Testing}. Cambridge University Press, 2020.
\bibitem{zhaoding} Anqi Zhao and Peng Ding. Regression-Based Causal Inference with Factorial Experiments: Estimands, Model Specifications and Design-Based Properties. \emph{Biometrika}, 109(3):799--815, 2022.
\bibitem{hahn} Jinyong Hahn. On the Role of the Propensity Score in Efficient Semiparametric Estimation of Average Treatment Effects. \emph{Econometrica}, 66(2):315--331, 1998.
\bibitem{rethinkharness} Yike Wang et al. Rethinking the Evaluation of Harness Evolution for Agents. arXiv:2607.12227, 2026.
\bibitem{landemets} K. K. Gordon Lan and David L. DeMets. Discrete Sequential Boundaries for Clinical Trials. \emph{Biometrika}, 70(3):659--663, 1983.
\bibitem{obf} Peter C. O'Brien and Thomas R. Fleming. A Multiple Testing Procedure for Clinical Trials. \emph{Biometrics}, 35(3):549--556, 1979.
\bibitem{ramdas} Aaditya Ramdas, Peter Gr\"unwald, Vladimir Vovk, and Glenn Shafer. Game-Theoretic Statistics and Safe Anytime-Valid Inference. \emph{Statistical Science}, 38(4):576--601, 2023.
\end{thebibliography}
\end{document}